%% file: main.tex
\documentclass[conference,compsoc]{IEEEtran}
\ifCLASSOPTIONcompsoc
  \usepackage[nocompress]{cite}
\else
  \usepackage{cite}
\fi
\ifCLASSINFOpdf
\else
\fi
\usepackage{amsmath}
\input{sections/commands}
\begin{document}
%
\title{PIDSBench: Towards Solid Ground for \\ Evaluating Provenance-based Intrusion Detection}


\author{
\IEEEauthorblockN{Lingzhi Wang}
\IEEEauthorblockA{University of South Carolina\\
lzwang@sc.edu}
}


%


\maketitle

\begin{abstract}
Provenance-based intrusion detection has become an active research area in response to Advanced Persistent Threats (APTs).
However, current evaluation practices and datasets can lead to misleading assessments of detection performance.
We show that evaluation results depend on three aspects of a benchmark (ground truth, metrics, and benign activity) and that current benchmarks have limitations in these aspects.
We systematically investigate these problems and develop a new evaluation methodology and benchmark to address them.
On the evaluation side, ground-truth annotation has been opaque, inconsistent, and coarse-grained, and conventional detection metrics fail to capture how early attacks are detected and which TTPs are covered.
On the dataset side, our analysis of the widely used DARPA Engagement 3 datasets reveals two limitations.
First, attacks and benign activity are separable by a context-free lookup table over single events.
Second, attack activity is temporally concentrated.
To address the annotation and metric problems, we introduce a layered attack annotation methodology to provide reproducible ground truth at multiple levels, and two new metrics, Time-weighted Entity Detection Precision (TW-EDP) and TTP Detection Precision (TTPDP), to evaluate early detection and TTP coverage.
To address the dataset limitations, we propose \SysName, a framework for building PIDS benchmarks.
\SysName uses an LLM computer-use agent to simulate normal users, generating diverse benign activity that changes from day to day.
It also records detailed attack execution information, enabling rigorous ground-truth annotation and the proposed metrics.
Moreover, \SysName records every scenario so that it can be replayed and modified, enabling controlled experiments that static datasets do not support.
On DARPA E3, switching to layered ground truth changes ADP by up to 63 percentage points, and the new metrics change how detectors rank.
We build and release a dataset with \SysName, and our experiments with two state-of-the-art PIDSs show that a single-event shortcut in DARPA E3 largely disappears in our datasets, and that how detectors compare depends on the benign scenario.
\end{abstract}


%
\IEEEpeerreviewmaketitle

\section{Introduction}
\input{sections/introduction}

\section{Background and Related Work}\label{sec:background}
\input{sections/related_work}

\section{Annotation and Metrics}\label{sec:annotation_metrics}
\input{sections/annotation_metrics}

\section{Revisit Existing Evaluation}\label{sec:understanding}
\input{sections/understanding}

\section{Building a Next-Generation Dataset}\label{sec:dataset}
\input{sections/build_dataset}

\section{Evaluation on New Dataset}\label{sec:evaluation}
\input{sections/evaluation}

\section {Limitations, Discussion, and Future Work}\label{sec:discussion}
\input{sections/discussion}

\section{Conclusion}\label{sec:conclusion}
\input{sections/conclusion}






\bibliographystyle{IEEEtran}
\bibliography{reference}
%



\appendices
\input{sections/appendix}

\end{document}

%% file: sections/commands.tex
\usepackage{booktabs}
\usepackage{pifont}
\usepackage{graphicx}
\usepackage{xspace}
\usepackage{multirow} 
\usepackage{arydshln}
\usepackage{graphicx}
\usepackage{xurl}
\usepackage[caption=false,font=footnotesize]{subfig}
\usepackage{tikz}
\usetikzlibrary{positioning,fit,arrows.meta,backgrounds,calc}
\usepackage{array}

\newcommand{\ie}{i.e.,\xspace}
\newcommand{\eg}{e.g.,\xspace}

\newcommand{\SysName}{{\scshape PidsBench}\xspace}

\newcommand{\NODOZE}{{\scshape NoDoze}\xspace}
\newcommand{\SLEUTH}{{\scshape Sleuth}\xspace}

\newcommand{\HOLMES}{{\scshape Holmes}\xspace}

\newcommand{\POIROT}{{\scshape Poirot}\xspace}
\newcommand{\FLASH}{{\scshape Flash}\xspace}
\newcommand{\KAIROS}{{\scshape Kairos}\xspace}

\newcommand{\NODLINK}{{\scshape NodLink}\xspace}

\newcommand{\RCAID}{{\scshape R-caid}\xspace}
\newcommand{\VELOX}{{\scshape Velox}\xspace}
\newcommand{\ORTHRUS}{{\scshape Orthrus}\xspace}
\newcommand{\CAPTAIN}{{\scshape Captain}\xspace}
\newcommand{\Aurora}{{\scshape Aurora}\xspace}

\usepackage{enumitem}
\setlist[itemize]{leftmargin=*, labelindent=5pt, labelsep=0.5em,
                  topsep=3pt, itemsep=2pt, parsep=0pt}
\setlist[enumerate]{leftmargin=*, labelindent=5pt, labelsep=0.5em,
                    topsep=3pt, itemsep=2pt, parsep=0pt}

%% file: sections/introduction.tex
Advanced Persistent Threats (APTs) have caused severe damage in recent years, affecting government agencies, critical infrastructure such as energy and utilities, as well as finance, healthcare, and technology companies~\cite{cisa2020solarwinds, mandiant2024mtrends}.
For example, in the SolarWinds supply-chain campaign, a trojanized software update reached thousands of organizations, including multiple U.S. federal agencies~\cite{solarwinds2020form8k, cisa2020solarwinds}.
APTs are highly customized, stealthy, and persistent.
Attackers tailor their tools to each target, blend into normal system activities, and remain in the victim network for months.
As a result, traditional detectors that inspect individual events or match known signatures struggle to catch them.
Detecting an APT requires correlating events and indicators across hosts and over long periods of time, and tracing them back to their causes.
This need has made provenance-based intrusion detection an active research area, and a large number of provenance-based intrusion detection systems (PIDSs) have been proposed recently~\cite{inam2023sok, cheng2024kairos, rehman2024flash, jia2024magic, li2024nodlink, jiang2025orthrus}.

In contrast to the steady stream of new detectors, the datasets used to evaluate them remain old, narrow, and repetitive.
In a random sample of 10 PIDS papers published in 2025 or later, all of them used datasets that are at least seven years old.
Evaluation practice also lacks a common standard.
Meanwhile, a growing number of open questions in this field call for new datasets and more rigorous evaluations.
For example, does intrusion detection actually need complex graph-level context, or is a simpler model sufficient~\cite{bilot2025sometimes}?
How robust are PIDSs against adversarial attacks~\cite{goyal2023mimicry, mukherjee2023provninja}?
And where is the gap between academic PIDSs and real-world needs~\cite{dong2023arewethere}?

Unfortunately, existing datasets and evaluations cannot support answering these questions.
First, there is no standard for ground-truth annotation, so results from different works are not comparable and are sometimes hard to reproduce.
On the same datasets, the number of labeled attack nodes can differ by more than two orders of magnitude in different works.
Second, existing metrics fail to reflect true performance in real-world intrusion detection.
For example, with existing metrics, we cannot tell whether a detector catches an attack in its early or late stages, nor whether it covers enough of the attack techniques to support attack explanation and reconstruction.
Finally, the narrow, repetitive benign activity in existing datasets makes attacks easy to detect, which leads to the risk of overestimating detector performance.
Liu et al.~\cite{liu2025logs} showed this issue in existing datasets but did not provide a dataset to address it.

In this paper, we propose a solution to each of these problems.
To address the coarse-grained and unstandardized annotation, we propose an evidence-backed layered annotation framework, which divides the attack labels into four layers and provides a standardized, auditable, and reproducible annotation methodology.
To address the limitations of existing metrics, we propose Time-weighted Entity Detection Precision (TW-EDP) and TTP Detection Precision (TTPDP), which reflect how early a detector catches an attack and how many attack techniques the detector covers.
To address overly simple detection scenarios, we propose \SysName, which uses an LLM agent to operate the machine and simulate diverse human user behavior, and runs attack chains from existing attack-emulation tools within the benign scenarios.
Moreover, datasets built with \SysName can be replayed, modified, and re-collected, with complete and detailed execution records for annotation and analysis.
Our experiments show that our annotation framework, metrics, and new dataset cover blind spots of existing evaluations and help answer open questions that existing evaluations cannot.

In summary, we make the following contributions:
\begin{itemize}
  \item We show that existing ground-truth annotation is inconsistent and unstandardized, and propose an evidence-backed layered annotation framework that yields finer-grained, reproducible, and auditable ground truth.
  \item We show that existing metrics cannot measure how early a detector catches an attack or how many of its TTPs it covers, and propose two metrics, TW-EDP and TTPDP, to address the issue.
  \item We propose \SysName, which simulates user behavior with an LLM-driven agent and produces replayable detection scenarios. We release the code of \SysName and the generated dataset.\footnote{\url{https://github.com/LexusWang/PIDSBench}.}
  \item We evaluate two state-of-the-art (SOTA) PIDSs on datasets generated by \SysName. The evaluation shows that \SysName\ enables more informative PIDS evaluation: it shows that a single-event shortcut that works on DARPA E3 does not carry over to our datasets, and that how detectors compare depends on the benign scenario.
\end{itemize}

The rest of the paper is organized as follows. \S\ref{sec:background} covers background and related work. \S\ref{sec:annotation_metrics} discusses the limitations of existing annotation and metrics and presents our solutions. \S\ref{sec:understanding} analyzes detection on the DARPA Engagement 3 datasets and identifies their limitations. \S\ref{sec:dataset} describes the design of \SysName, and §\ref{sec:evaluation} evaluates detectors on our new benchmark. §\ref{sec:discussion} and §\ref{sec:conclusion} give the discussion and conclusion.

%% file: sections/related_work.tex
\subsection{Provenance-based Intrusion Detection}

A \emph{provenance graph} organizes low-level system activities as a directed graph whose nodes are system entities (e.g., processes, files, and network sockets) and whose edges are timestamped system events (e.g., read, write, execute, connect).
Because the graph keeps the data/control flow and causal relations between events across processes, time, and hosts, it allows a defender to connect the scattered steps of a multi-stage attack and to trace an alert back to its root cause and forward to its impact~\cite{inam2023sok}.
Early work used provenance mainly for post-incident forensics~\cite{lee2013beep,ma2016protracer}, i.e., backward and forward tracing from the point of compromise.
Later systems also learned to extract attack stories or behavior abstractions from audit logs~\cite{alsaheel2021atlas,zeng2021watson}.

The field then moved from investigation to real-time detection.
\SLEUTH~\cite{hossain2017sleuth} propagates trustworthiness and confidentiality tags along the provenance graph and raises alerts on suspicious information flows.
\HOLMES~\cite{milajerdi2019holmes} maps low-level events to MITRE ATT\&CK tactics and correlates them along the kill chain into high-level attack scenarios.
\POIROT~\cite{milajerdi2019poirot} hunts for known threats by aligning query graphs extracted from threat intelligence with the provenance graph.
\NODOZE~\cite{hassan2019nodoze} and RapSheet~\cite{hassan2020rapsheet} use provenance context to triage and correlate alerts produced by existing detectors.
These systems are interpretable, but they depend on expert-written rules or prior knowledge of the attack.
\CAPTAIN~\cite{wang2025captain} reduces this dependence by tuning the parameters of a rule-based detector with gradient descent on benign data.

Most recent PIDSs instead learn a model of benign behavior and flag deviations from it, so that previously unseen attacks can be detected. Early learning-based systems work at the level of whole graphs or paths: Unicorn~\cite{han2020unicorn} summarizes evolving provenance graphs with graph sketches, ProvDetector~\cite{wang2020provdetector} embeds rare causal paths to find stealthy malware, SIGL~\cite{han2021sigl} detects abnormal software installations with graph autoencoders, and ProGrapher~\cite{yang2023prographer} embeds snapshots of the graph and detects anomalies in their sequence. Because a graph-level alert still leaves the analyst to locate the attack inside a large graph, later systems moved to finer granularity. ShadeWatcher~\cite{zeng2022shadewatcher} casts detection as recommendation over system entities. \KAIROS~\cite{cheng2024kairos} combines a temporal graph network with time-window-based anomaly reconstruction, \FLASH~\cite{rehman2024flash} pairs semantic node embeddings with a graph neural network for node-level detection, MAGIC~\cite{jia2024magic} uses masked graph representation learning, and \NODLINK~\cite{li2024nodlink} targets online, fine-grained detection. \RCAID~\cite{goyal2024rcaid} embeds root-cause information into the node representations to resist evasion, and \ORTHRUS\cite{jiang2025orthrus} focuses on attributing alerts to the responsible attack entities. Overall, the field has moved from expert rules to learned models, from graph-level to node-level alerts, and toward increasingly complex temporal graph models.

\subsection{PIDS Evaluation and Dataset}

\noindent\textbf{Evaluation.}
As the detectors have grown more sophisticated, several studies have questioned how well they actually work.
Goyal et al.~\cite{goyal2023mimicry} and Mukherjee et al.~\cite{mukherjee2023provninja} showed that graph-level detectors can be evaded by mimicking benign behavior.
Inam et al.~\cite{inam2023sok} systematized provenance-based auditing and its open problems, and Dong et al.~\cite{dong2023arewethere} reported a large gap between academic PIDSs and the needs of industrial endpoint detection and response.
Most recently, Bilot et al.~\cite{bilot2025sometimes} re-evaluated eight SOTA PIDSs in a unified framework and found that simple models often match or outperform complex ones.

\noindent\textbf{Datasets.}
Classic host intrusion detection datasets~\cite{cunningham1999darpa98,lippmann2000darpa99,forrest1996unm,creech2014adfa} record system calls without the arguments needed to build provenance graphs~\cite{liu2025logs}.
Partly for this reason, much early work was evaluated on self-collected or proprietary enterprise data~\cite{liu2018priotracker,hassan2019nodoze,wang2020provdetector,hassan2020rapsheet,han2021sigl}, which other researchers cannot access or reproduce.
Therefore, several public provenance datasets have been released.
StreamSpot~\cite{manzoor2016streamspot} contains short traces of five benign scenarios and one drive-by-download attack, each repeated 100 times.
The DARPA Transparent Computing (TC) program released the data of its third (E3) and fifth (E5) red-team engagements~\cite{darpa_tc_e3,darpa_tc_e5}.
Each covers about two weeks of activity on hosts instrumented by different teams.
The follow-up OpTC release~\cite{darpa_optc} records Windows hosts in an enterprise network over nine days.
Individual research groups have also published datasets alongside their systems, including Unicorn~\cite{han2020unicorn}, ATLAS~\cite{alsaheel2021atlas} and its re-collection ATLASv2~\cite{riddle2023atlasv2}.

In practice, evaluation has concentrated on a few of these datasets.
Even papers that use the same dataset often choose different subsets.
Ground truth adds a further source of inconsistency.
The DARPA releases describe each attack only in natural-language reports, so each work derives its own node-level labels~\cite{cheng2024kairos,goyal2024rcaid,jiang2025orthrus}, and labels for the same attack can differ substantially between papers.
Recent studies have begun to examine the quality of these datasets.
Liu et al.~\cite{liu2025logs} found that the benign background activity in popular datasets is highly regular.
Nearly 60\% of process neighborhoods can be predicted from their own history.
They also found that the conspicuousness of the attacks varies widely between datasets, and that experimental artifacts such as logging gaps and machine downtime can inflate detection results.
Cai et al.~\cite{cai2026nextgen} argued that existing datasets are outdated and rely on scripted benign workloads.
These findings suggest that the problems with the datasets limit what current evaluations can tell us about PIDSs.

\noindent\textbf{Benign activity generation.}
Scripted workload generators, such as those used in the DARPA engagements, produce repetitive background activity~\cite{liu2025logs}.
Cyber ranges use frameworks such as GHOSTS~\cite{updyke2018ghosts}, whose non-player characters drive real applications (browsers, office documents, and shells) along preconfigured timelines for training exercises.
Chimera~\cite{yu2026chimera} lets multiple LLM agents act as employees in containers, where they use terminal, browser, and file tools to simulate benign and insider-threat activity, and collects application logs, network traffic, and system calls for insider threat detection.
\SysName instead targets provenance-based detection: its agent operates an unmodified Windows desktop through screenshots, keyboard, and mouse, and every scenario is recorded so that it can be replayed and annotated with layered ground truth.

%% file: sections/annotation_metrics.tex
Before turning to benchmark datasets, we first discuss evaluation methodology, including ground-truth annotation and metric design.
The evaluation methodology is the foundation of a benchmark.
If the annotation or the metrics are flawed, the evaluation remains flawed even with a high-quality dataset.
In this section, we first describe the problems in annotation and metrics, and then present our solutions: a new annotation framework and new evaluation metrics.

\subsection{Layered Attack Annotation}\label{sec:gt}

\subsubsection{Problems in Existing Annotation}
We identify two major problems in existing ground-truth annotations: coarse granularity and inconsistency.

\noindent\textbf{Coarse granularity.}
Existing annotations typically partition nodes into binary classes, \ie{} malicious or benign.
Nodes with the same label are treated uniformly in evaluation.
However, for intrusion detection, this binary scheme is inadequate for two reasons.
First, nodes have different roles in the attack and thus different values for detection.
Some are core attack entities with high detection value, \eg{} the attacker’s IP, key payloads, or C2 agent processes. 
Others are just peripheral entities that the attack touched but did not control.
A common example is \texttt{/etc/passwd}, which attackers frequently read.
On one hand, it should not be marked malicious because it is indispensable to normal operation, and is only passively accessed rather than actively driven by the attack.
Flagging it as malicious would penalize detectors that choose not to report it, and encourage more alarms on those peripheral entities.
On the other hand, it should not be labeled benign either, since it genuinely participates in the attacker’s campaign.
Labeling it benign would unfairly count related alerts as false positives.
Such entities must be identified as a separate class to avoid skewing evaluation.

Second, annotators hold varying degrees of confidence across entities.
In practice, the label of a node is sometimes uncertain.
One reason is that many attack reports are written by humans and therefore contain inaccuracies and omissions, which sometimes makes it hard to determine whether an entity belongs to the attack.
Another is that reports cannot describe everything that happens on the system and may omit some low-level activity.
For instance, launching a single payload expands into many low-level system events, such as library loads, temporary files, and DNS lookups.
The report author cannot enumerate, and may not even know about, those details.
We need to identify and properly label those hidden entities to get a complete and accurate ground truth.

\noindent\textbf{Inconsistency.}
Different annotators use different, undocumented labeling procedures, producing wildly divergent annotations of the same dataset that cannot be audited or reproduced.
On DARPA E3 CADETS, for example, \ORTHRUS labels 76 malicious nodes, REAPR labels 1,428, and ThreaTrace labels 12,858.
For comparison, our layered annotation of CADETS contains 56 L0 and L1 entities, which serve as positives, and 174 L2 and L3 entities.
The composition also differs sharply: \ORTHRUS{}’s labels comprise 40 processes, 18 files, and 18 network nodes; all 1,428 of REAPR’s labeled nodes are processes; and 99.63\% of ThreaTrace’s malicious nodes are files.
Only 11 nodes appear in all three ground truths as commonly agreed attack entities.
Because none of these efforts publish their labeling methodology, their annotations cannot be analyzed, reproduced, or assessed.

\subsubsection{Evidence-backed Layered Annotation}

To address these problems, we propose a new annotation method.
It offers finer granularity through layered labels, which divide attack-related entities into four levels.
It also comes with a reproducible annotation pipeline, so that the community can reproduce, audit, modify, and version the ground truth.
We start the pipeline from the attack metadata, including reports, notes, source code, scripts, and playbooks.
We label the core attack entities controlled by the attacker, and then follow causal and data-flow relations to label the remaining related entities layer by layer.
The four layers are defined as follows.

\begin{itemize}
  \item \textbf{L0 (manifest anchors):} entities that the attack metadata shows to be controlled or created by the attacker, such as exploited processes, dropped payloads, and attacker servers, and that can be uniquely identified in the audit data.
  \item \textbf{L1 (causal propagation):} entities causally derived from L0 or L1 entities after they were compromised, i.e., child processes they spawn, files they create, and processes that execute their files; propagation repeats until no new entity is added.
  \item \textbf{L2 (forward periphery):} entities that attack data flowed into, i.e., files written or network endpoints contacted by an L0 or L1 entity.
  \item \textbf{L3 (backward periphery):} entities the attack read data from, such as \texttt{/etc/passwd} read by an attacker process.
\end{itemize}

Note that L1 follows causal edges along the entire chain, whereas L2 and L3 follow data-flow edges for only one hop. Users may choose to follow more hops, but we stop at one because beyond the first hop, a data-flow edge no longer tells us whether an entity was actually influenced by the attack, and any real spread of attacker control should already be captured by L0 and L1.

We release the annotation code and describe the full process.
The pipeline has three steps.
First, an annotator compiles the list of L0 entities from the attack metadata.
This is the only manual step in the pipeline, because attack metadata comes in many forms.
To make it auditable, we provide a standard template in which every L0 entity records its evidence, its rationale, the contributor's name, and a version number, which supports version control, reproduction, and auditing by the community.
In addition, the annotator maps the event types of the dataset's schema to our causal and data-flow edge types.
This is a one-time effort per schema; we provide the mapping for the DARPA Engagement datasets.
The second step starts from the L0 entities.
The pipeline follows causal edges and adds every entity it reaches to L1, repeating until no new entity is found.
Third, starting from the L0 and L1 entities, the pipeline follows data-flow edges for one hop to label L2 and L3 nodes. Downstream entities become L2 and upstream entities become L3.

\subsection{More Informative Metrics}\label{sec:metrics}
\subsubsection{Problems in Existing Metrics}
Conventional detection metrics, such as true positive rate (TPR) and false positive rate (FPR), are not suitable for PIDS evaluation since they could be sensitive to threshold selection.
Threshold-agnostic metrics, such as area under the receiver operating characteristic curve (AUROC) and area under the precision-recall curve (AUPRC), cannot reveal practical performance on heavily imbalanced PIDS datasets, where we emphasize precision due to the risk of alarm fatigue, and sometimes it is not necessary to detect all attack nodes.

To address these shortcomings, Bilot et al. introduced the Attack Detection Precision (ADP)~\cite{bilot2025sometimes}.
ADP borrows the AUPRC paradigm by using a curve-based formulation to eliminate the influence of threshold selection.
It replaces the traditional node-level recall with the attack-level recall.
An attack is counted as detected as long as any one of its nodes is flagged.
ADP shifts the evaluation focus from finding as many attack nodes as possible toward minimizing false alarms while ensuring that each attack is covered by at least one detected node.
While reasonable in some settings, ADP ignores that different attack nodes carry different value in detection and response.
We prefer to detect nodes in early attack stages so that we have more time for response before the attack reaches its later stages.
However, ADP is unable to evaluate the timeliness of detection.

Existing metrics also cannot evaluate the coverage of detected attack behaviors.
In practice, we hope the detectors can flag more tactics, techniques, and procedures (TTPs).
Consider two detectors, each of which flags five attack nodes.
In the first case, the five nodes are spread across five distinct stages of the attack and are associated with five different TTPs.
In the second case, all five entities are concentrated in a single stage and tied to the same TTP.
Existing metrics fail to reflect this difference between these two cases.

Motivated by these problems, we introduce two new metrics for PIDS evaluation: \textit{Time-weighted Entity Detection Precision (TW-EDP)}, which weights detected attack entities based on their position in the attack lifecycle, and \textit{TTP Detection Precision (TTPDP)}, which rewards detectors for flagging more TTPs.

\subsubsection{Time-weighted Entity Detection Precision (TW-EDP)}
Like AUPRC and ADP, TW-EDP is the area under a curve, so it does not depend on threshold selection.
Taking an anomaly detector as an example, nodes are ranked by their anomaly scores in descending order.
As the threshold is lowered, more attack nodes are detected and more false alarms are triggered.
The x-axis of the curve is precision.
The y-axis is a weighted node-level recall, where earlier attack nodes receive larger weights.
For example, if one of ten attack nodes is detected, the standard recall is 10\%, whereas the weighted recall is over 10\% if the detected node occurs early in the attack and below 10\% if it occurs late.

Computing TW-EDP requires the order of attack nodes.
One option is to order attack entities by the physical time when they first appear in the logs.
However, an entity’s first activity time is not always the point when it is involved in the attack.
For example, an injected process may have been running long before the injection.
A better option is to order entities by the attack steps recorded in attack metadata, such as attack reports, attack scripts, or red-team logs.

Let $A_i$ be the $i_{th}$ attack in the dataset.
Its metadata shows that it has $K_i$ steps.
For each entity $v \in A_i$, let $s_i(v)$ be the rank of the earliest step that involves $v$ , and let $\tau_i(v) = s_i(v)/(K_i - 1) \in [0,1]$ be its normalized logical time ($0$ = earliest).
If an attack has a single step ($K_i = 1$), we set $\tau_i(v) = 0$ for all its entities.
We weight $v$ by
\begin{equation}
  w_i(v) = f\big(\tau_i(v)\big),
\end{equation}
where $f$ is non-increasing with $f(0) = 1$. We consider a linear weight
$f(\tau) = 1 - \tau$ and an exponential weight $f(\tau) = e^{-\lambda \tau}$, where
$\lambda$ controls how strongly early entities are favored.
In our experiments, we use the exponential weight with $\lambda = 3$, so that an entity in the first step of an attack weighs about 20 times as much as one in the last step.
TW-EDP is the area under the curve of weighted entity coverage against node-level precision:
\begin{equation}
  \text{TW-EDP} = \int_0^1 E(p)\, dp,
\end{equation}
where $E(p)$ is the average weighted share of each attack's entities detected at
precision $p$:
\begin{equation}
  E(p) = \frac{1}{k} \sum_{i=1}^{k}
         \frac{\sum_{v \in A_i \cap R(p)} w_i(v)}{\sum_{v \in A_i} w_i(v)}.
\end{equation}
$R(p)$ is the set of detected nodes under precision $p$.
Each attack contributes equally to $E(p)$ regardless of its size, so large
attacks do not dominate the metric.

\subsubsection{TTP Detection Precision (TTPDP)}
An attack consists of several adversary behaviors and techniques, \ie{} TTPs.
A detector that flags many entities of a single TTP gives the analyst a narrower view of the attack than one that flags fewer entities spread over several TTPs.
Let $T_i$ be the set of TTPs of attack~$i$, and $A_{i,t}$ be the set of entities involved in TTP $t$.
TTP~$t$ is detected at precision $p$ if at least one of its entities is flagged.
Similar to ADP,
\begin{equation}
  \text{TTPDP} = \int_0^1 C(p)\, dp,
\end{equation}
where $C(p)$ is the average share of each attack's TTPs detected at precision $p$:
\begin{equation}
  C(p) = \frac{1}{k} \sum_{i=1}^{k}
         \frac{\big|\{\, t \in T_i \mid A_{i,t} \cap R(p) \neq \emptyset \,\}\big|}{|T_i|}.
\end{equation}

Table~\ref{tab:metric-comparison} compares the four threshold-agnostic metrics for PIDS evaluation, which are all curve-based metrics.
ADP was proposed as an alternative to AUPRC.
In this paper, we identify limitations of ADP and propose TW-EDP and TTPDP.
The four curves share a common form.
Their x-axis is node-level precision, which indicates the number of false alarms an analyst must examine.
Their y-axis reflects the ``recall'' in different ways.
AUPRC uses the node-level recall across all attacks;
ADP considers how many attacks are detected by at least one node;
TW-EDP prioritizes early detection in the node-level recall;
and TTPDP evaluates recall from the perspective of TTP.

Our goal is not to replace existing metrics, but to make PIDS evaluation more informative and comprehensive.
Each metric answers a different question (Table~\ref{tab:metric-comparison}), and the same detector may rank differently under
each of them (see \S\ref{sec:revisit-metrics} and \S\ref{sec:eval-metrics}).
More ideas can be plugged into the same form to evaluate detection results from other angles.


\begin{table*}[t]
\centering
\caption{Comparison of the four detection--precision curves. The area under each curve gives the scalar metric.}
\label{tab:metric-comparison}
\small
\renewcommand{\arraystretch}{1.25}
\begin{tabular}{@{}>{\bfseries}l *{4}{>{\raggedright\arraybackslash}p{3.4cm}}@{}}
\toprule
 & \textbf{AUPRC} & \textbf{ADP} & \textbf{TW-EDP} & \textbf{TTPDP} \\
\midrule
x-axis            & \multicolumn{4}{c}{Node-level precision} \\
\addlinespace
y-axis            & Node recall
                  & Share of attacks detected
                  & Weighted share of each attack's entities detected
                  & Share of each attack's TTPs detected \\
\addlinespace
Detection unit    & Node & Attack & Node & TTP \\
\addlinespace
Question answered & How many attack nodes are found?
                  & Is each attack found at all?
                  & How early is the detection?
                  & How many TTPs are detected? \\
\bottomrule
\end{tabular}
\end{table*}

%% file: sections/understanding.tex
With the new annotation method (\S\ref{sec:gt}) and metrics (\S\ref{sec:metrics}), we revisit existing PIDS evaluation results.
We use PIDSMaker~\cite{bilot2025sometimes}, a unified framework that reimplements eight SOTA PIDSs.
We use PIDSMaker's implementations and retrain four detectors whose optimized hyperparameters are published.
Each detector is trained and tested with four random seeds.
We re-annotated the datasets used in their evaluation.
We first verify whether our new ground truths and metrics can provide different results or new insights.
We then analyze the results and datasets to investigate two counterintuitive phenomena in this area. 
We try to identify whether these two phenomena are caused by potential limitations of existing benchmark datasets.

\subsection{Evaluation with New Ground Truths and Metrics}\label{sec:revisit}
In this section, we first verify whether the evaluation results would change under our new ground truth and metrics.
Second, we investigate whether our new ground truth and metrics can lead to meaningful insights or new conclusions.
To isolate the effect of the ground truth and the metrics, we keep everything else as
in the original evaluation.
We use the three datasets on which PIDSMaker compares its detectors.
The DARPA reports do not name ATT\&CK techniques, so we map each red-team action in the reports to a technique with one fixed table and attach the techniques to the L0 and L1 entities manually.

\subsubsection{Finding 1: Inaccurate ground truth substantially changes ADP}

\begin{table}[h!]
\centering
\caption{Change in average ADP (pp) when the ground truth is switched from \ORTHRUS's to ours. \rlap{$^\dagger$} marks cells where the four seeds do not all change in the same direction.}
\label{tab:revisit-adp-change}
\small
\begin{tabular}{@{}lrrr@{}}
\toprule
\textbf{Detector} & \textbf{CADETS} & \textbf{THEIA} & \textbf{CLEARSCOPE} \\
\midrule
\VELOX   & $+1.4$\rlap{$^\dagger$}     & $-26.5$             & $+9.0$  \\
\ORTHRUS & $0.0$              & $+12.5$\rlap{$^\dagger$}     & $+62.9$ \\
\KAIROS        & $-4.0$\rlap{$^\dagger$}     & $-13.7$             & $+50.0$ \\
\NODLINK       & $-9.5$             & $-23.3$             & $+0.3$  \\
\bottomrule
\end{tabular}
\end{table}

We evaluate the same detection results using our ground truth and the ground truth in the PIDSMaker implementation (originally from \ORTHRUS).
We show the best result under each ground truth.
When using our annotation, we exclude L2 and L3 nodes, \ie{} they do not count as FP or FN.
As Table~\ref{tab:revisit-adp-change} shows, switching to our ground truth substantially changes the ADP, and the direction of the change is not consistent.
In some cases, the old ground truth underestimates a detector because it misses attack nodes that the detector finds.
For example, \ORTHRUS's ground truth for CLEARSCOPE misses two exploited Firefox processes, although the attack report states that both exploits succeeded.
The detectors assign these processes high anomaly scores, but the old ground truth ignores them and counts them as false positives.
In other cases, the old ground truth makes a detector look better, either because it labels some false positives as attack nodes, or because it uses an L2 or L3 node as evidence of detection.
Recall that ADP counts an attack detected if any one of its nodes is detected, so the result depends largely on the attack node with the highest anomaly score.
For example, for \VELOX on THEIA, the first detected node in the old ground truth is an unnamed network node, an L2 node in our ground truth.
The node is connected to an attack process in the graph, but it carries no information and has no other events, so we cannot confirm whether it belongs to the attack.
It also does not provide much valuable information for response.
In this case, to detect an L0 or L1 node, the threshold must be lowered to reach nodes with lower anomaly scores, which brings in more false positives.
Across all our runs, 20\% (and 44\% on THEIA) of first detected nodes under old annotations are L2 or L3 nodes.
By our definition, L2 and L3 nodes lie between the core attack entities and benign entities, and whether they belong to the attack cannot be fully determined, so we exclude them from the evaluation.
Counting them as benign instead would overstate false positives and lower ADP by up to 50 percentage points on CLEARSCOPE.
This shows again that layered labels are essential for obtaining accurate and meaningful results.

Our goal is not to provide perfect ground truth.
Our own labels may also contain inaccuracies.
Instead, our annotation framework offers a standardized way to audit, revise, and manage ground truth, so that the community can keep improving it and maintain a consistent shared version.
We will release the annotations used in this paper and continue to maintain and update them.

\subsubsection{Finding 2: Different metrics can change the rankings of PIDS}\label{sec:revisit-metrics}
\begin{figure}[h]
\centering
\includegraphics[width=0.8\columnwidth]{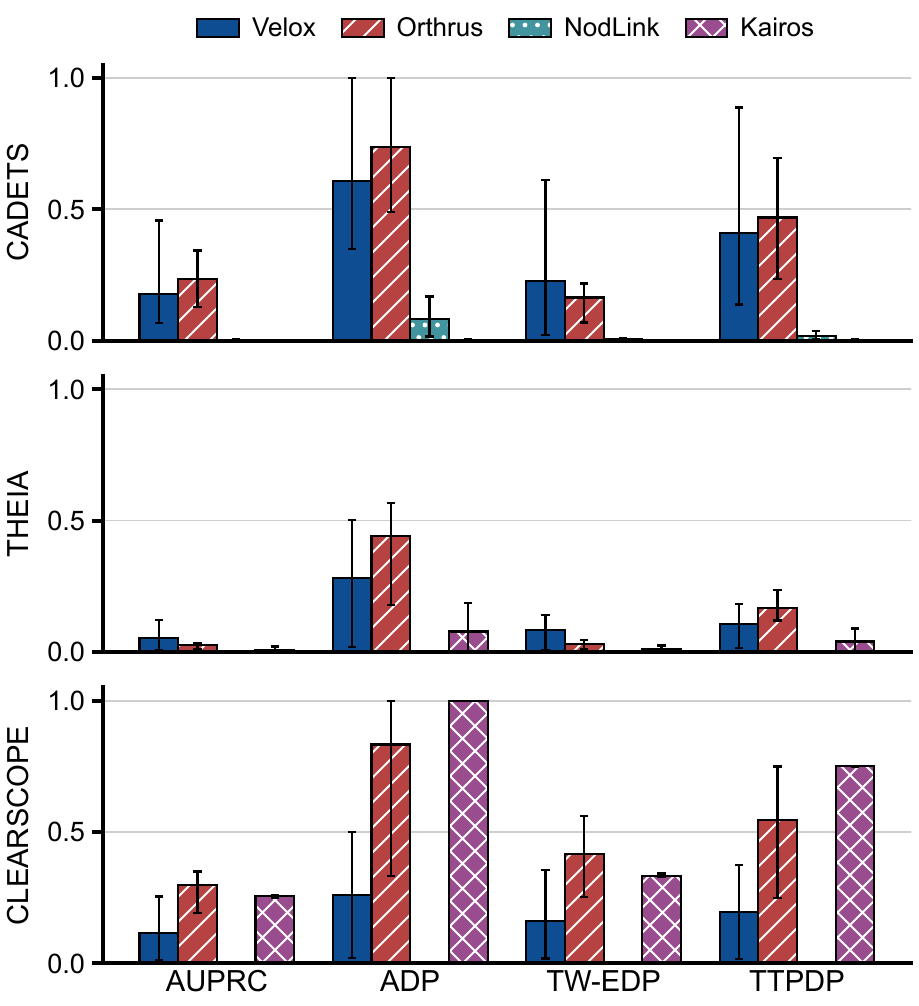}
\caption{Scores of four detectors under different metrics. Each bar is the mean over four seeds and whiskers show the minimum and maximum.}
\label{fig:metric-scores}
\end{figure}

We compute different metrics based on the same ground truth and report each detector at its best epoch.
As Fig.~\ref{fig:metric-scores} shows, the choice of metric affects the performance.
For each dataset, there is no detector that leads on all metrics. 
Although the detectors’ scores generally follow the same trend across metrics, each metric shows different relative gaps and offers a different perspective.
For example, on CADETS, \ORTHRUS outperforms \VELOX on the other three metrics, whereas \VELOX scores higher on TW-EDP, suggesting that \VELOX is relatively better at detecting early attack entities.
Similarly, on CLEARSCOPE, \KAIROS leads on ADP and TTPDP, while \ORTHRUS leads on AUPRC and TW-EDP.

As Fig.~\ref{fig:metric-scores} shows, the results are not stable across different runs, which makes it hard to draw firm conclusions about the detectors.
The PIDSMaker authors also acknowledge this instability~\cite{bilot2025sometimes}.
We reproduced the PIDSMaker experiments and report the results.
Our point is that different metrics evaluate detectors from different perspectives, and a comprehensive evaluation should include all of them.


\subsubsection{Limitations}
Our annotation in this experiment is limited by the attack reports of the DARPA Engagement.
Many steps in the reports have no timestamp, so we can only order them by their position in the report.
The reports are also sometimes inconsistent internally or conflict with the recorded data.
For example, a deletion that the report marks as failed (``rm xdev (failed)'') appears as a successful deletion in the audit data.
As a result, annotating these datasets inevitably requires human expertise and judgment, which introduces potential inaccuracies and biases.
This limitation calls for new benchmark datasets that contain more detailed metadata, which we discuss in \S\ref{sec:dataset}.

\subsection{Two Counterintuitive Phenomena}
The experiment in \S\ref{sec:revisit} shows that fine-grained ground truth and more informative metrics can lead to substantially different evaluation results.
In this section, we turn to the datasets and ask how they shape the outcome of an evaluation.
Specifically, we study two counterintuitive phenomena in existing evaluation results.
First, why does a simpler, single-event-based detector outperform the graph-based detector in PIDS?
Second, why does a detector with a short-term memory outperform those keeping a long-term memory?
We aim to verify whether those counterintuitive conclusions are caused by the limitations of the benchmark dataset.




\subsubsection{Why does a simple detector outperform a complex detector}\label{sec:shortcut-1}
Bilot et al.~\cite{bilot2025sometimes} report that \VELOX, a single-event-based detector, achieves strong detection performance across many PIDS datasets.
\VELOX\ computes the anomaly score of each edge only from the features of its two endpoints and its event type.
Given the features of the source and destination nodes, a two-layer MLP with non-linear activation predicts a probability distribution over event types.
The anomaly score of the edge is the cross-entropy loss of the correct event type.
Thus, if the trained model finds it harder to predict the edge type based on the endpoint nodes, the anomaly score will be higher.
Conversely, if the model predicts the correct event type confidently, the event receives a low anomaly score.
A node's anomaly score is the maximum score over its edges.
This contradicts the intuition that the long-term, graphical provenance is needed for intrusion detection.
We investigate whether \VELOX's strong performance stems from the dataset's limitations.

Our analysis shows that \VELOX\ performs well on the DARPA E3 datasets because, in these datasets, the single-event patterns are significantly different between benign activity and attacks.
On one hand, the pair of source and destination features in attacks occurs rarely during training.
On the other hand, for node pairs that do occur in training, the event types seen in the attacks rarely occur between them in training.

We call the source feature, the destination feature, and the event type of an edge a \emph{triple}.
We first confirm that the anomaly score of an edge only depends on its triple.
The experiment also shows that for the node pairs that occur at least 10 times during training, the anomaly score of a triple is related to their frequency in the training set (the Spearman correlation between the score and log frequency is 0.61--0.70 on CADETS, 0.81--0.87 on THEIA, and 0.78--0.85 on CLEARSCOPE).
In other words, for feature pairs that are common in training, \VELOX\ essentially reproduces how often each event type occurs between the pair.
Therefore, the design and result of \VELOX both show that it assumes that attack events are rare in the training data at the single-event level.

This assumption contradicts our intuition about APTs.
Real APTs disguise their activities, so individual events usually look normal.
We therefore regard this single-event-based discriminability as a shortcut in the PIDS benchmark datasets, which is a common pitfall of evaluation in security~\cite{arp2022dos}.
We analyze the DARPA Engagement 3 datasets, find this shortcut, and highlight three cases.

\noindent\textbf{Case 1: rare file execution under \texttt{/tmp} (CADETS).}
In the training data, there are 4,294 events between processes and files under \texttt{/tmp}, but none of them is an \texttt{EXECUTE} event.
In the test data, there are 14 \texttt{EXECUTE} events under \texttt{/tmp}, and all of them belong to the attacks.

\noindent\textbf{Case 2: rare network events of the attacks (CADETS).}
In the training data, there are 4,688 events between processes and external IP addresses on port 80, only three of which are \texttt{SENDTO} events.
In the test data, there are 24 \texttt{SENDTO} events.
None of them is benign.
Similarly, in the training set, there is no \texttt{RECVFROM} event between a process and a high port of an external IP address.
However, there are five such events in the test data, and all of them involve attack-related nodes.

\noindent\textbf{Case 3: how connections are recorded (THEIA).}
In the training data, Firefox and external IP addresses are connected by 18,214 events.
All of them are \texttt{SENDTO} events.
In the test data, there are six \texttt{CONNECT} events from Firefox to an external IP address, and four of them come from the attack.
However, all \texttt{CONNECT} events in training from Firefox go to the DNS server or an unknown IP.
This difference likely reflects how these events were recorded rather than an unusual behavior of the attack itself.

The shortcuts are caused by the monotonous and unrealistic benign activity in the dataset.
For example, in real systems, installers and build scripts routinely execute files from \texttt{/tmp}, and many programs, such as updaters and command-line tools, exchange data with external web servers.
At the same time, attackers place payloads in ordinary locations rather than \texttt{/tmp} and communicate through legitimate IP addresses~\cite{mitre-T1036, mitre-T1071}.
In Case 3, we are not sure why there is no \texttt{CONNECT} event from Firefox to an external IP address.
It could be the result of data loss or a bug in the data collector.

We use an experiment to expose this shortcut directly.
We show that the DARPA E3 datasets are easily separable.
A simple, general, context-free rule over single events is enough to separate the attacks and achieve a good ADP score.
Note that we summarize those rules after analyzing the entire dataset and only use these rules to disclose the characteristics of the datasets rather than proposing a detector.
Therefore, these results cannot be interpreted as ``detection'' results.
That said, those rules are general and do not contain any test-specific information.
It is possible for a real-world security operator to write those rules after experiencing and analyzing some attacks.

We map every node to a coarse category with a few generic rules.
Processes are either merged into one category or grouped by executable name; files are grouped by their directory truncated to a few levels; and network endpoints are grouped by the class of the remote IP address, with or without the port.
Combining these options gives 12 rules (Appendix~\ref{app:lookup}), and we report the best of them.

We build a lookup table from the training data.
The key is a category triple $(c_s, t, c_d)$, consisting of the source category $c_s$, the event type $t$, and the destination category $c_d$, and the value $C(c_s, t, c_d)$ is the number of this triple in the training set.
We also record $N(c_s, c_d)$, the number of training events between the two categories of any event type.
The anomaly score of a test event is $-\log \frac{C(c_s, t, c_d) + 1}{N(c_s, c_d) + K}$, where $K$ is the number of event types.
An event receives a high anomaly score when its type rarely occurs between two categories that are frequently connected.
As in \VELOX, the anomaly score of a node is the maximum score of its events, and we compute ADP to show the separability.

Table~\ref{tab:lookup-e3} shows the results.
On both CADETS and THEIA, the lookup table reaches a higher ADP than every detector.
In contrast, the same lookup table built on uncategorized node features achieves an ADP of at most 0.003 on CADETS.
This suggests that the detectors can learn the single-event categories we identified.
Meanwhile, it also shows that these datasets are simple.
The attacks are separable by a small number of category-level rules.
On CLEARSCOPE, we did not find a simple rule that separates the attack well, and this is also a dataset on which \VELOX performs markedly worse.


\begin{table}[t]
\centering
\caption{ADP of the category lookup table and of the detectors (mean over four seeds).}
\label{tab:lookup-e3}
\begin{tabular}{lccc}
\toprule
Method & CADETS & THEIA & CLEARSCOPE \\
\midrule
Lookup table (categorized)   & \textbf{0.758} & \textbf{0.727} & 0.006 \\
Lookup table (uncategorized) & 0.003          & 0.143          & 0.003 \\
\midrule
\VELOX   & 0.608 & 0.281 & 0.261 \\
\ORTHRUS & 0.738 & 0.442 & 0.833 \\
\KAIROS  & 0.004 & 0.078 & \textbf{1.000} \\
\NODLINK & 0.083 & 0.003 & 0.005 \\
\bottomrule
\end{tabular}
\end{table}

\subsubsection{Why does short-term memory outperform long-term memory}\label{sec:limitation-short-term}
APT attackers typically dwell in a victim’s network for a long time, disguise their actions, and interleave them with benign-looking behavior~\cite{han2020unicorn, goyal2023mimicry}.
This leads to an intuition that a well-performing detector should be able to consider events within a long-term context window.
The existing evaluation results on DARPA E3 datasets point in a different direction.
\ORTHRUS significantly outperforms \KAIROS in our evaluation (\S\ref{sec:revisit}).
Both \KAIROS and \ORTHRUS build on a temporal graph network (TGN) with graph attention; however, \ORTHRUS drops TGN’s memory module~\cite{bilot2025sometimes}, the component that keeps a long-term state for every node.
In the implementation of PIDSMaker, \ORTHRUS scores an edge based on the 20 most recent interactions of each endpoint, which is not a long range given the density of activities in some systems.
The result seems to suggest that long-term memory is unnecessary, conflicting with our intuition again.

We first measure how long each attack in DARPA E3 lasted (Table~\ref{tab:e3-report-attacks}).
According to the report, the average attack duration is 260 minutes.
However, if we exclude the two attacks that failed to start and one outlier attack that idled for several days waiting for the mail relay, the remaining 24 attacks last 45 minutes on average (median 38 minutes).
75\% of them last less than one hour, and 42\% less than 15 minutes.
These attacks do not have a long dwell time for two reasons.
First, the attackers did not make enough effort to stay dormant for evasion.
Second, technical problems repeatedly forced the attackers to switch methods, which split the campaign into many short, dense sessions.

The attacks in the DARPA E3 dataset also do not contain enough evasion techniques to blend in with benign activities.
In other words, the attackers did not perform benign-like, evasive operations during the attack process.
Our measurements show that attacks are rarely interleaved with other interactions.
For each L0 and L1 entity, we define the first events with each other attack entities as core attack events.
We then measure the intervals between consecutive core attack events.
On CADETS, 58\% of the 48 intervals contain no other interaction.
On THEIA, 79\% of the 431 intervals contain none.
Payload files are a typical example.
The payloads are usually executed immediately after being downloaded, and none of their intervals on CADETS (8\% on THEIA) contain other activity.
Such concentrated attacks may favor detectors with a short context window.
As the attack steps follow each other tightly, even a short detection window can contain the attack context.
Real APTs, however, actively interleave their actions with benign ones.
MITRE ATT\&CK documents several techniques for this purpose, including Process Injection (T1055)~\cite{mitre-T1055}, which runs malicious code inside a legitimate process so that its actions mix with the process's normal activity; System Binary Proxy Execution (T1218)~\cite{mitre-T1218}, which performs malicious actions through trusted system binaries; and Scheduled Transfer (T1029)~\cite{mitre-T1029}, which times exfiltration to blend with normal traffic patterns.
Whether this explains why \ORTHRUS, which drops the long-term memory of TGN, outperforms \KAIROS on these datasets remains open; we discuss it in \S\ref{sec:discussion-long-term}.

\begin{table}[h!]
\centering
\small
\caption{Intervals between consecutive core attack events of an attack entity. CLEARSCOPE is omitted because its L0/L1 entities have almost no events with each other in the logs.}
\label{tab:attack-intervals}
\begin{tabular}{lrrr}
\toprule
 & Total & Intervals without & Median interval \\
Dataset & intervals & other interactions & length \\
\midrule
CADETS & 48 & 28 (58\%) & 33.4\,s \\
THEIA & 431 & 340 (79\%) & 1.2\,s \\
\bottomrule
\end{tabular}
\end{table}

\subsection{Insights for the New Dataset}\label{sec:insights}

Our analysis reveals two limitations of DARPA E3 datasets.
First, benign and attack activity can be separated at the single-event level.
Second, the attacks are concentrated, lacking evasive techniques against PIDS.
These limitations then lead to two insights for building a new dataset.

\noindent\textbf{Insight 1: Benign activities should be more diverse and realistic to create enough overlap with the attack events.}
Based on our analysis of DARPA E3, the shortcut stems mostly from the narrow benign behaviors.
For example, processes never execute any file under \texttt{/tmp} among thousands of file executions during training.
Therefore, any file execution from \texttt{/tmp} looks very obvious during testing and then exposes the attack.
We thus need to diversify benign behaviors in the dataset.
On the other hand, the variety of benign activity depends on the detection scenarios.
For instance, it is normal for an office user to rarely execute files from \texttt{/tmp}.
Therefore, the goal of the benchmark datasets is not to make detection as hard as possible.
Instead, we need to include different benign scenarios and evaluate PIDS with different scenario combinations.

\noindent\textbf{Insight 2: Attacks should contain more evasive efforts.}
Since the datasets are used for PIDS evaluation, we should at least assume that the attacker has some basic knowledge about provenance.
Beyond achieving attack objectives, an attacker should attempt to hide its activity at the provenance level~\cite{goyal2023mimicry}.
The datasets should reflect these efforts.
The evasion efforts should spread across different levels.
The attacker can manipulate the node and event features by masquerading as legitimate files (T1036), using common interpreters (T1059), and communicating over common application-layer protocols (T1071).
It can spread its steps over time, e.g., by deferring execution through scheduled tasks or event triggers (T1053, T1546) and by staging data and exfiltrating it slowly or at fixed times (T1074, T1030, T1029).
It can interleave its actions with benign ones, e.g., by injecting into a busy legitimate process (T1055), which also ties the attack to a long-running, highly connected node and causes dependency explosion.
It can also break or lengthen causal chains, e.g., by executing through intermediaries (T1218, T1546.012).
In addition, to support ablation evaluation, the dataset should provide variants of the same attack that differ in one factor at a time.

%% file: sections/build_dataset.tex
\subsection{Requirements for the Dataset}\label{sec:dataset-requirements}
Our previous analysis reveals three requirements for the next-generation PIDS dataset.

\noindent\textbf{R1: Fine-grained metadata.}
The dataset must provide enough details to support layered annotation in \S\ref{sec:gt} and the new metrics in \S\ref{sec:metrics}.
Specifically, (i) for every attack it should provide first-hand execution logs rather than reports written by people after the fact; (ii) the metadata needs to include attack step order and timing to support TW-EDP, and MITRE ATT\&CK techniques to support TTPDP.

\noindent\textbf{R2: Realistic and diverse.}
The dataset must avoid the limitations in \S\ref{sec:understanding}.
Benign activity must be realistic and diverse so that there is no shortcut to separate attacks and benign backgrounds.
Attacks must include evasion efforts and try to blend in with benign activity.

\noindent\textbf{R3: Replayable.} Existing datasets are collected from a one-shot execution: once an attack has run, only the data collected at that time exists.
We require that the detection scenarios can be replayed, which has two benefits.
First, we can record the same scenario with different data collectors to obtain traces from different layers.
Second, the detection scenario can be modified to support controlled experiments.
For example, attack steps can be changed to build evasion attacks; benign activity can be varied to test robustness; and the same attack can be integrated into different detection scenarios for ablation studies.

In this paper, we propose \SysName to construct the benchmark datasets that meet these requirements.
\SysName simulates user behavior with an LLM computer-use agent, which makes the benign activity more diverse and flexible than scripted simulation.
It employs existing attack-emulation tools, which generate and execute attacks and provide detailed metadata.
Therefore, for every scenario, besides the static data, users can replay the entire scenario.

\begin{figure}
    \centering
    \includegraphics[width=0.85\linewidth]{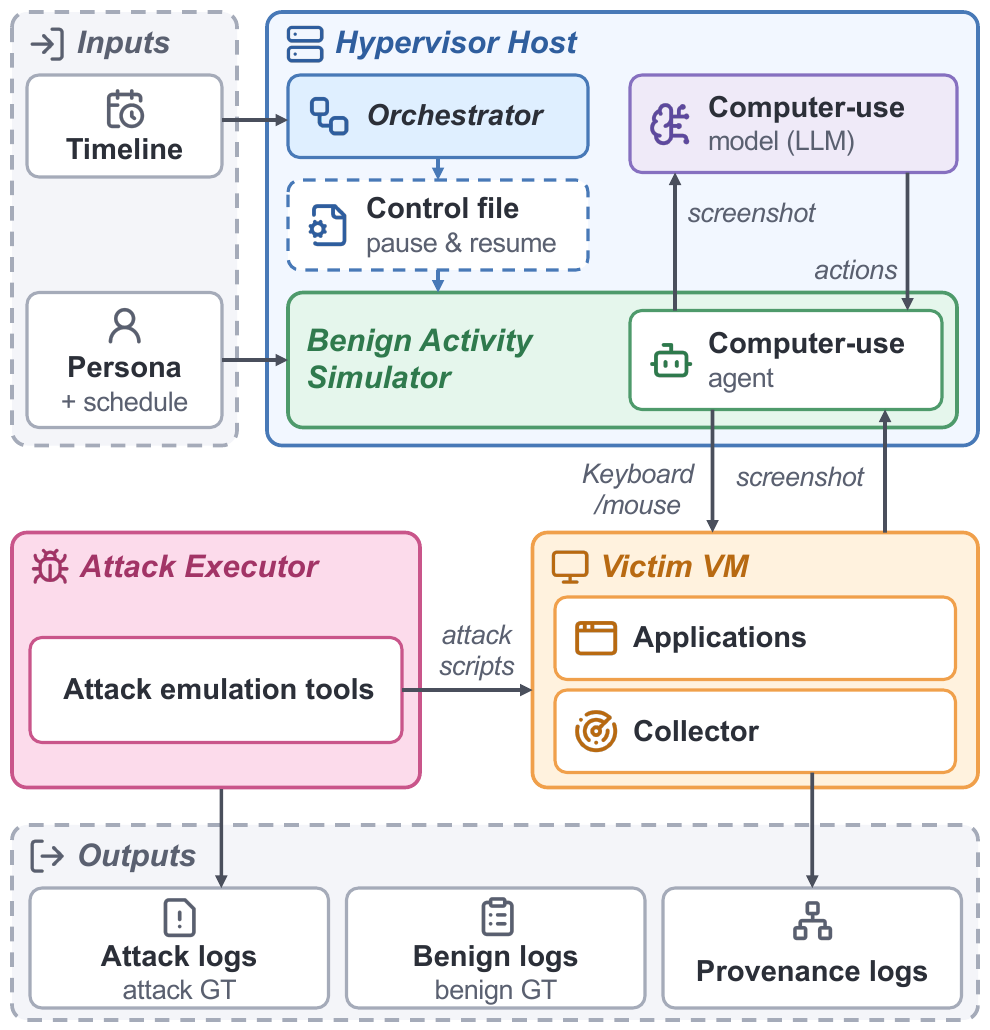}
    \caption{Architecture of \SysName.}
    \label{fig:placeholder}
\end{figure}

\SysName consists of three components: a \emph{Benign Activity Simulator}, an \emph{Attack Executor}, and an \emph{Orchestrator}, which respectively simulate benign activity, execute attacks, and coordinate the timeline.
Before data collection, the user prepares the persona files for the benign activity and an executable attack script.
The user then writes a timeline that specifies the total duration of the run, the periods of benign activity, and the points when the user needs to interact with the victim machine.
During the benign periods of the timeline, the Orchestrator lets the agent simulate a normal user.
When the timeline reaches an attack interaction, the Orchestrator pauses the agent and hands the virtual machine to the user.
After finishing the interactive part of the attack, the Orchestrator returns control to the Benign Activity Simulator.

\subsection{Benign Activity Simulator}
\label{sec:dataset-benign}

For each benign scenario, the user deploys the environment (a virtual machine), installs the required software, and defines the corresponding persona.
Each persona consists of two files, a persona file and a schedule file.
The persona file describes who the user is, which software is available, what to do in each phase of the day, and restrictions.
The schedule file specifies the order and duration of the phases.
For example, the persona file of the developer scenario gives an overview of the developer's role, the available tools and software, rules to follow at work, and the phases of a workday.
In the \texttt{morning\_arrival} phase, the developer is told to ``open Edge, read 2--3 developer news or blog posts.''
Users can choose not to specify which site or blog to visit, which brings variety to the dataset.
In the \texttt{lunch} phase, the developer is not required to do anything.
Users can edit the schedule file to arrange those phases.

The core of the Benign Activity Simulator is a computer-use agent.
The agent repeatedly takes a screenshot, passes it to a computer-use model, and executes the mouse and keyboard actions the model returns.
Screenshots and input are handled by the hypervisor, so no agent process runs inside the virtual machine and the agent leaves no trace in the collected data.
The agent also manages the pace of execution.
It tells the model the elapsed time and the phase the schedule currently prescribes, types at human speed, and manages the model's context window.
If the model finishes its tasks early and tries to move to a phase whose start time has not yet come, the agent rejects the move and keeps it in the current phase with low-intensity activity.
Every action and the model's accompanying explanation are logged with a timestamp as ground truth for the benign activity.
This addresses the poorly documented benign activity of existing datasets.

\subsection{Attack Execution}\label{sec:pidsbench-attack}
\SysName does not generate attacks itself.
It runs attack chains produced by existing attack-emulation tools and records their execution.
Such tools, including Atomic Red Team~\cite{atomicredteam}, MITRE Caldera~\cite{caldera}, and \Aurora\cite{wang2026aurora}, provide replayable attack scripts together with rich metadata, such as the commands, timing, and the MITRE ATT\&CK techniques.
In this paper, we use attack chains generated by \Aurora, which composes multi-stage chains whose steps are causally linked.
This causal dependency is essential for provenance-based detection.

In this paper, we study two attack scenarios.
The first is a \textit{download-and-execute} attack.
The victim downloads and runs a payload that connects back to the attacker's command-and-control (C2) server, through which the attacker escalates privileges, dumps credentials, and establishes persistence.
The second is an \emph{insider data-collection} attack, where an insider with valid credentials uses only built-in tools, without any implant or C2, to bulk-copy sensitive files, archive them, and exfiltrate the archive to removable media.

On top of these two scenarios, we incorporate three evasion techniques.
Masquerading (T1036): the payload is renamed and placed in the normal user's folder, and malicious scheduled tasks carry benign-looking names such as \texttt{DevToolsSync}.
Execution through scheduled tasks (T1053.005): persistence is established with a scheduled task instead of a registry Run key, and the collection commands are launched by the Task Scheduler, so they no longer descend from the attack's own process and are spread out in time among benign activity.
Blending with common traffic (T1071.001, T1105): the payload is downloaded with the built-in \texttt{curl.exe}, and both the download and the C2 connection use HTTPS on port 443, as benign tools on the machine do.

Please note that a broader study of attack scenarios and evasion techniques is beyond this paper's scope.
We use these attacks and evasion techniques to show the limitations of existing evaluations.

\subsection{Orchestrator}
The Orchestrator coordinates the interactive steps of an attack with the Benign Activity Simulator.
Before running a detection scenario, the user specifies the benign-activity configuration and the attack, and writes a timeline that defines the duration of the scenario, the periods for the Benign Activity Simulator, and the points for user interaction.
The Orchestrator first starts the Benign Activity Simulator.
When the timeline reaches an interaction point, it pauses the agent and prompts the user to perform the interactive step, waits until the user has finished, and then resumes the agent.
The Orchestrator records the span of each pause.

The Orchestrator and the Benign Activity Simulator communicate asynchronously through a file.
Following the timeline, the Orchestrator writes a control file that asks the agent to pause, resume, or stop.
The agent checks this file periodically.
On a pause request, the agent stops calling the model, releases the screen, and acknowledges the request in the file.
Once the user has finished the interaction, the Orchestrator writes a resume request, and the agent continues from the current screen.
In this way, we can simulate, for example, a victim who downloads a file from a malicious site in the middle of normal web browsing.


%% file: sections/evaluation.tex
In this paper, we identified limitations in the existing PIDS evaluation and benchmark datasets.
We addressed these limitations with \SysName.
In this section, we evaluate SOTA PIDSs on datasets generated with \SysName from five angles, each corresponding to an existing limitation.
First, we test whether the datasets generated by \SysName contain the single-event shortcuts found in DARPA E3, and compare the diversity of their benign activity with that of E3 (\S\ref{sec:eval-benign-simulator}).
Second, we combine different attacks with different benign scenarios and show that detection results, and even the ranking of detectors, depend on both (\S\ref{sec:eval-rq1}).
Third, we build attack variants with evasion efforts to show and use them to examine the detection mechanisms of each PIDS in detail (\S\ref{sec:eval-evasion}).
Fourth, we score the same detection results under layered ground truth and show that layered annotation changes how detectors and attacks compare (\S\ref{sec:eval-gt}).
Finally, we compare the detectors under TW-EDP and TTPDP and show that the two metrics reveal differences that ADP cannot (\S\ref{sec:eval-metrics}).


\subsection{Experiment Setup}\label{sec:eval-setup}

\noindent\textbf{Benign scenarios.}
We build two benign scenarios using \SysName.
Each scenario contains a persona with its own role, tools, and daily schedule.
An LLM-driven computer-use agent follows the schedule for a full day on a dedicated Windows virtual machine (\S\ref{sec:dataset-benign}).
Appendix~\ref{app:scenarios} describes the scenarios in detail.
\begin{itemize}
  \item \textbf{Office}: a marketing coordinator who writes documents and browses the web
  with a few built-in applications.
  \item \textbf{Dev}: a software developer who writes and runs Python and PowerShell scripts, works with Git and command-line tools, and downloads packages and utilities from the Internet.
\end{itemize}

\noindent\textbf{Attack chains.}
As mentioned in \S\ref{sec:pidsbench-attack}, we build five attack chains in two groups based on two attack scenarios.
Group A1 includes two variants of download-and-execution attack:
\begin{itemize}
  \item \textbf{A1.1 (overt)}: a ten-step intrusion adapted from an existing attack
  chain~\cite{wang2026aurora}.
  The victim runs a downloaded implant; the attacker gains an elevated session, dumps the
  SAM, SYSTEM, and SECURITY registry hives, exfiltrates them over the C2 channel, and
  installs a persistence entry. It makes no attempt to hide.
  \item \textbf{A1.2 (stealthy)}: a variant of A1.1 with the same steps and the same
  ATT\&CK techniques. Only the appearance of each step changes, so that the attack
  resembles the work of the Dev persona: the implant is named and placed like a developer
  utility, it is downloaded with a command-line tool over HTTPS, the C2 channel uses
  port~443, and persistence uses a scheduled task.
\end{itemize}
Group A2 includes three variants that change the shapes of the provenance graph:
\begin{itemize}
  \item \textbf{A2.1 (collect, few files)}: the same insider theft as A2.2, but the script copies only credential files and a few top-level folders and documents. So the copying process has a small neighborhood.
  \item \textbf{A2.2 (collect)}: an insider data theft.
  A logged-in user runs a PowerShell script that bulk-copies source code, documents, and credential files into a staging folder and compresses them into an archive.
  The attack uses no malware and no network, and every tool it uses also appears in the Dev scenario.
  \item \textbf{A2.3 (collect, scheduled)}: the same theft as A2.2, but the script only registers scheduled tasks with benign-looking names, which start each copy from the Task Scheduler one minute apart, so the copies no longer descend from the attack's process and are spread over eight minutes among benign activity.
\end{itemize}
Appendix~\ref{app:attacks} describes each chain step by step.

A detection scenario combines one benign scenario with one attack chain.
Since every attack chain can be combined with every benign scenario, the five chains and two scenarios yield ten detection scenarios.
We evaluate eight of them, running A2.1 and A2.3 on Dev only.
The goal of this paper is not to build a comprehensive dataset containing many detection scenarios.
Instead, we want to show that the datasets generated by \SysName can yield different evaluation results or new questions.
We discuss the coverage of benign behaviors and attack techniques in \S\ref{sec:limitations-coverage}.

We run all attack simulations on a lab server with two Intel Xeon Platinum 8358 CPUs and 1~TB of RAM, running Ubuntu 22.04.
Each benign scenario runs in its own VirtualBox~7.0 virtual machine with 4 vCPUs and 4~GB of RAM, and the attacker runs in a separate Kali Linux virtual machine (4 vCPUs, 4~GB of RAM) connected to the victims through an isolated host-only network.
We train and evaluate all detectors with PIDSMaker~\cite{bilot2025sometimes} on a cloud server with 32 vCPUs, 128~GB of RAM, and one NVIDIA L4 GPU (24~GB).
\SysName is implemented in Python: the benign agent drives each virtual machine through Claude Sonnet~5 with the computer-use tool, an ETW-based collector inside each virtual machine records host events, and our parser converts them into provenance graphs in the PIDSMaker input format.

\subsection{Effect of Benign Activity Simulator}\label{sec:eval-benign-simulator}
We first examine whether the datasets generated by \SysName contain the shortcut we found in the DARPA E3 datasets.
A shortcut means that, because of unrealistic settings, benign and attack activities can be separated by simple single-edge features without any graph context.
We use the method in \S\ref{sec:shortcut-1} to detect such shortcuts.
A set of generic rules maps each edge's source and destination to a coarse category, so every edge becomes a triple of source category, event type, and destination category.
Each test edge is mapped to a triple with the same rules, and its anomaly score is the negative logarithm of a smoothed frequency from the training data, in one of two forms: the frequency of the triple among all training edges (joint), or the share of its event type among the training edges between the same two categories (cond).
In short, an edge is more anomalous when its triple occurs less often in training, or its event type occurs less often between the two categories in training.
A node's anomaly score is the maximum score of its edges.
We try 12 ways to map an edge to a categorized triple.
The details of those rules can be found in Appendix~\ref{app:lookup}.
We apply the same rules to the E3 datasets and datasets from \SysName.
For each dataset, we report the highest ADP over the 12 rules in Table~\ref{tab:lookup}.

\begin{table}[h!]
\centering
\footnotesize
\setlength{\tabcolsep}{4pt}
\caption{ADP of a lookup table and of two PIDS.}
\label{tab:lookup}
\resizebox{\columnwidth}{!}{%
\begin{tabular}{lrrrr}
\toprule
 & \multicolumn{2}{c}{Lookup table} & \VELOX & \ORTHRUS \\
\cmidrule(lr){2-3}
Data & cond & joint & & \\
\midrule
E3-CADETS & 0.758 & 0.840 & 0.608 & 0.738 \\
E3-THEIA & 0.727 & 0.002 & 0.281 & 0.442 \\
E3-CLEARSCOPE & 0.006 & 0.333 & 0.261 & 0.833 \\
\midrule
Office+A1.1 & 0.119 & 0.083 & 0.023 & 0.999 \\
Office+A1.2 & 0.163 & 0.109 & 0.007 & 0.999 \\
Office+A2.2 & 0.206 & 0.114 & 0.106 & 0.006 \\
\midrule
Dev+A1.1 & 0.041 & 0.006 & 0.002 & 0.097 \\
Dev+A1.2 & 0.055 & 0.126 & 0.002 & 0.021 \\
Dev+A2.1 & 0.133 & 0.028 & 0.043 & 0.008 \\
Dev+A2.2 & 0.832 & 0.920 & 0.286 & 0.309 \\
Dev+A2.3 & 0.593 & 0.660 & 0.158 & 0.082 \\
\bottomrule
\end{tabular}}
\end{table}

Table~\ref{tab:lookup} shows that the simple rules separate attack and benign activity well on CADETS and THEIA, even better than the two SOTA PIDS.
On \SysName, the same rules fail in six of the eight scenarios, where the best rule reaches an ADP of 0.21.
This confirms that the E3 datasets contain shortcuts, and that \SysName reduces them.
Our evaluation also reveals a strong single-event signal in two of our own datasets.
As Table~\ref{tab:lookup} shows, the lookup table reaches a high ADP on Dev+A2.2 and Dev+A2.3.
The reason is that both collection attacks stage the collected files in \texttt{C:\textbackslash Users\textbackslash Public}; and no process writes to this directory during training.
In real attacks, adversaries do frequently use \texttt{C:\textbackslash Users\textbackslash Public}, while benign users rarely write to it, so this behaves more like a genuine detection signal than a shortcut.
Nevertheless, we acknowledge it as a limitation of our datasets: changing the staging directory of the collected files would easily remove this signal.

We further examine the diversity of the benign activity.
To reduce the effect of different collection granularities, we keep only five basic event classes across different datasets (read, write, execute or load, process creation, and network), which capture the basic relationships between entities.
Table~\ref{tab:diversity-richness} reports how many distinct system entities appear per 10{,}000 events.
The two \SysName datasets involve more distinct files, directories, external subnets than the three E3 datasets.
We also count the distinct process neighborhoods~\cite{liu2025logs} per 10{,}000 events, and the \SysName datasets are considerably richer.
The E3 datasets not only contain fewer kinds of neighborhoods, but also concentrate more on a few kinds: the ten most frequent neighborhoods cover 61--100\% of the process instances in E3, compared with 52--55\% in \SysName.
This indicates that process behavior in E3 is narrow and repetitive.

\begin{table}[h]
\centering
\footnotesize
\setlength{\tabcolsep}{4pt}
\caption{Distinct entities per 10{,}000 events (median over windows). External /24 subnets group public remote addresses by their first three octets. $^*$64\% of the file events in CADETS have no path.}
\label{tab:diversity-richness}
\resizebox{\columnwidth}{!}{%
\begin{tabular}{lrrrrr}
\toprule
 & \multicolumn{2}{c}{PIDSBench} & \multicolumn{3}{c}{DARPA E3} \\
\cmidrule(lr){2-3} \cmidrule(lr){4-6}
 & Office & Dev & CADETS & THEIA & CLEARSCOPE \\
\midrule
Process names & 44 & 25 & 29 & 18 & 7 \\
Files & 5{,}550 & 5{,}929 & 32$^*$ & 596 & 35 \\
Directories & 466 & 713 & 16$^*$ & 69 & 11 \\
External /24 subnets & 184 & 16 & 2 & 7 & 1 \\
Process neighborhood & 105 & 90 & 34 & 58 & 7 \\
Top-10 neighborhood & 55\% & 52\% & 76\% & 61\% & 100\% \\
\bottomrule
\end{tabular}}
\end{table}

Table~\ref{tab:diversity-novelty} compares the benign activity in the test data with that in the training data.
We measure the share of test events that involve an unseen entity during training.
The test data of \SysName contains significantly more new content.
In contrast, the test days of the E3 datasets rarely involve new entities.
We believe the \SysName setting is closer to real deployments.
In practice, a detector inevitably encounters unseen entities and behaviors at test time. 
Evaluating PIDS on test data that differs little from training data risks overestimating the detection performance.

\begin{table}[h]
\centering
\footnotesize
\setlength{\tabcolsep}{4pt}
\caption{Share of test events that involve an unseen entity in the training data.}
\label{tab:diversity-novelty}
\resizebox{\columnwidth}{!}{%
\begin{tabular}{lrrrrr}
\toprule
 & \multicolumn{2}{c}{PIDSBench} & \multicolumn{3}{c}{DARPA E3} \\
\cmidrule(lr){2-3} \cmidrule(lr){4-6}
 & Office & Dev & CADETS & THEIA & CLEARSCOPE \\
\midrule
Process names & 4.2\% & 5.1\% & 0.0\% & 0.0\% & 0.0\% \\
Files & 53.6\% & 65.9\% & 1.3\% & 8.2\% & 25.3\% \\
Directories & 8.3\% & 44.7\% & 0.0\% & 1.6\% & 8.0\% \\
External /24 subnets & 18.1\% & 7.2\% & 0.0\% & 0.5\% & 0.0\% \\
\bottomrule
\end{tabular}}
\end{table}

\subsection{Attack Scenario Construction}\label{sec:eval-rq1}

To isolate the effect of the attack and benign activities, we run two attack chains, A1.1 and A1.2, on two benign backgrounds, Office and Dev.
For each scenario, we train \ORTHRUS and \VELOX on the first eight hours of a benign training day, use the remaining two hours for validation, and test on the two attack days.
We keep other conditions fixed across different scenarios, including the infrastructure, the data processing pipeline, and the detector configurations.
We select the model epoch with the lowest validation loss and report the average metrics over four random seeds. 
The result is shown in Table~\ref{tab:eval-rq1}.


\begin{table*}[h!]
\centering
\caption{Detection of each attack chain on the Office and Dev scenarios. Values are means over four seeds at the epoch with the lowest validation loss (standard deviation at most 0.048). The best result is in bold.}
\label{tab:eval-rq1}
\begin{tabular}{llcccccccccc}
\toprule
& & \multicolumn{2}{c}{ADP} & \multicolumn{2}{c}{AUROC} & \multicolumn{2}{c}{TW-EDP} & \multicolumn{2}{c}{TTPDP} & \multicolumn{2}{c}{FP before 1st TP} \\
\cmidrule(lr){3-4} \cmidrule(lr){5-6} \cmidrule(lr){7-8} \cmidrule(lr){9-10} \cmidrule(lr){11-12}
Attack & Scenario & Orthrus & Velox & Orthrus & Velox & Orthrus & Velox & Orthrus & Velox & Orthrus & Velox \\
\midrule
\multirow{2}{*}{A1.1 (overt)} & Office & \textbf{0.999} & 0.023 & \textbf{0.847} & 0.749 & \textbf{0.145} & 0.004 & \textbf{0.501} & 0.005 & \textbf{0} & 42 \\
 & Dev & \textbf{0.097} & 0.002 & \textbf{0.625} & 0.598 & \textbf{0.017} & 0.001 & \textbf{0.034} & 0.001 & \textbf{38} & 574 \\
\midrule
\multirow{2}{*}{A1.2 (stealthy)} & Office & \textbf{0.999} & 0.007 & \textbf{0.884} & 0.813 & \textbf{0.292} & 0.006 & \textbf{0.308} & 0.006 & \textbf{0} & 1{,}138 \\
 & Dev & \textbf{0.021} & 0.002 & 0.562 & \textbf{0.591} & \textbf{0.008} & 0.001 & \textbf{0.009} & 0.001 & \textbf{68} & 8{,}970 \\
\midrule
\multirow{2}{*}{A2.2 (collect)} & Office & 0.006 & \textbf{0.106} & \textbf{0.802} & 0.760 & 0.004 & \textbf{0.020} & 0.005 & \textbf{0.044} & 1{,}212 & \textbf{17} \\
 & Dev & \textbf{0.309} & 0.286 & 0.859 & \textbf{0.876} & \textbf{0.235} & 0.194 & \textbf{0.245} & 0.233 & 497 & \textbf{11} \\
\bottomrule
\end{tabular}
\end{table*}

Table~\ref{tab:eval-rq1} shows that evaluation results depend on both the attack and the benign activity of a benchmark.
The same attack can yield very different results merely because the benign activity differs, and, likewise, the same benign scenario can yield very different results when the attack changes.

For example, \ORTHRUS detects attacks A1.1 and A1.2 very well in the Office scenario, reaching an ADP of 1.00 on both.
In the Dev scenario, however, its ADP on the same attacks drops sharply to 0.097 and 0.021, and all other metrics decline substantially as well.
In contrast, \VELOX on attack A2.2 improves when moving from Office to Dev.
We attribute this to the nature of the two scenarios: the Dev scenario contains many installations, program runs, and tests that developers perform every day, whereas the Office scenario mostly consists of editing and managing documents.
Attacks A1.1 and A1.2 therefore hide easily in the dense background activity of Dev, while A2.2, which mainly collects files, stands out less in Office, where file access is a common user behavior.

The scenario also changes the conclusions drawn when comparing detectors.
If we evaluated only A1.1 and A1.2 in the Office scenario, we would likely conclude that \ORTHRUS is a substantially stronger detector than \VELOX.
In the Dev scenario, however, \ORTHRUS degrades to the level of \VELOX, and both perform poorly.
On A2.2, \ORTHRUS is even outperformed by \VELOX in some cases.
A1.1 and A1.2 mainly download and execute a payload, and each event of this pattern is common on its own, especially in Dev.
\VELOX, which scores based on single events, therefore performs poorly, while \ORTHRUS benefits from the graph context.
In A2.2, by contrast, the attacker collects many user files and thus interacts with many benign files, which dilutes the attack signal at the graph level and makes the attack entities harder for \ORTHRUS to distinguish.

These results show that a detector can perform well in one scenario yet poorly in another.
PIDS evaluation results should therefore be interpreted together with the benign and attack activity of the benchmark.
To support fair and meaningful comparisons, PIDS benchmarks should cover combinations of multiple attack campaigns and benign scenarios, and should document both the benign and the attack activity thoroughly.

\subsection{Effect of Evasion Attempts}\label{sec:eval-evasion}
Insight~2 (\S\ref{sec:insights}) suggests that benchmark datasets should include attacks with evasion efforts.
To show how \SysName supports controlled and reproducible evaluation of evasion attempts, we build two series of attacks.

A1.2 modifies A1.1 to imitate the behavior of a benign developer.
The implant is named and placed like a developer utility (T1036.005), and downloaded in the background.
It moves traffic from a non-standard port to port 443 (from T1571 to T1071.001); and replaces the registry Run key with a scheduled task, which is more common in the developer scenario (from T1547.001 to T1053.005).
As Table~\ref{tab:eval-rq1} shows, the evasion barely reduces the curve-based metrics.
The evasion does, however, raise the cost of the first detection. 
In three of the four scenarios, detecting at least one attack node costs more false positives.
The effect is much stronger on \VELOX.

Further analysis shows that \VELOX is less robust because of its single-event detection mechanism.
In A1.1, the user downloads the payload with the browser and then moves it to the public folder.
This move is rare in our training data (the users usually download files to their personal folders) and is then captured by \VELOX.
In A1.2, the payload is directly downloaded to a tool folder using a command, and that obvious edge disappears.
\ORTHRUS does not depend on this single edge for detection, thus showing more robustness.
The other evasion techniques have no visible effect on \VELOX, because it is not able to detect the corresponding nodes before the evasion.
For \ORTHRUS, moving traffic to port 443 even made the connection more anomalous, raising questions for further study.



\begin{table}[t]
\centering
\caption{Data collection attacks on the Dev scenario (mean over four seeds).}
\label{tab:collect-variants}
\small
\begin{tabular}{@{}lrrrr@{}}
\toprule
 & \multicolumn{2}{c}{ADP} & \multicolumn{2}{c}{FP before 1st TP} \\
\cmidrule(lr){2-3}\cmidrule(l){4-5}
Variant & \ORTHRUS & \VELOX & \ORTHRUS & \VELOX \\
\midrule
A2.1         & 0.008 & 0.043 & 1,803 & 45 \\
A2.2        & 0.265 & 0.181 &   777 & 12 \\
A2.3   & 0.082 & 0.158 & 2,048 & 27 \\
\bottomrule
\end{tabular}
\end{table}

A2.1 to A2.3 are a series of data-collection attacks, which involve evasion efforts in terms of the provenance graph shape.
A2.1 copies fewer critical files to minimize its footprint in the graph, while A2.2 and A2.3 collect thousands of files.
A2.1 and A2.2 collect data from a single process within seconds, while A2.3 splits the collection into six processes through the Task Scheduler and spreads the collection over eight minutes among benign activity.
Table~\ref{tab:collect-variants} shows that both A2.1 and A2.3 become harder to detect (the A2.2 results differ slightly from Table~\ref{tab:eval-rq1} because they come from a separate training run on the same data).
In all three variants, \VELOX has fewer FPs before the first TP.
We investigate the anomaly scores to analyze the effect of changing the attack spread.
\VELOX gives every collection process exactly the same anomaly score in all three variants since it is not sensitive to changes in the graph shape.
\ORTHRUS does react to the changes, but in the opposite direction: once the collections are spread by the Task Scheduler and mixed with benign activity in A2.3, their anomaly scores are even higher.

Although this experiment does not demonstrate the effectiveness of each evasion technique, it brings new research questions.
It also shows that \SysName supports controlled and repeated experiments.
All attacks and benign scenarios in \SysName can be modified and replayed.
When we find a shortcut in a dataset, or an evasion that does not work, \SysName supports changing only that factor and replaying the entire detection scenario, which traditional static datasets cannot.

\subsection{Necessity of Layered Ground Truth}\label{sec:eval-gt}

We next show the necessity of layered annotation for PIDS evaluation.
We use attacks A2.1, A2.2, and A2.3 because they all involve file collection, a scenario requiring fine-grained ground truth.
This is because, besides the core attack scripts and the collection processes, the provenance graph of these attacks contains many user files read by the attacker (L3) and many copies the attacker creates while staging the collected data (L1).
If the annotation does not distinguish between these entities, or simply leaves some of them out, the evaluation becomes incomplete and potentially biased.

\begin{figure}[t]
\centering
\subfloat[ADP on A2.2.\label{fig:gt-layers-adp}]{%
  \includegraphics[width=0.44\columnwidth]{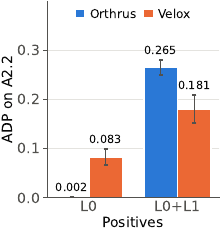}}\hfill
\subfloat[\ORTHRUS AUC on A2.1--A2.3.\label{fig:gt-layers-auc}]{%
  \includegraphics[width=0.54\columnwidth]{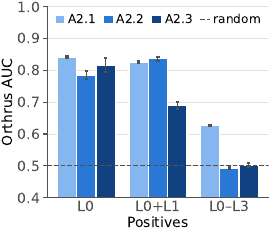}}
\caption{The evaluation results under different ground-truth definitions. Bars show means over four seeds and error bars show the standard deviation.}
\label{fig:gt-layers}
\end{figure}

Figure~\ref{fig:gt-layers} uses two examples to show that the layered ground truth contributes to the evaluation.
All numbers are calculated using the same detector results with different ground truths.
Figure~\ref{fig:gt-layers-adp} compares \ORTHRUS and \VELOX on A2.2.
When only the L0 nodes are positive, i.e., when we only ask whether a detector finds the core of the attack, the ADP of \ORTHRUS is close to zero and far below that of \VELOX.
When the L1 nodes are added, \ORTHRUS outperforms \VELOX, which means that \ORTHRUS detects the staging copies better than \VELOX does.
The layered ground truth thus supports a finer-grained evaluation.
In this scenario, \ORTHRUS is more sensitive to the files the attacker creates, whereas \VELOX, possibly because it scores each event on its own, is better at finding the attacker's processes but less sensitive to the creation of many files.

The layered ground truth also changes how we compare attacks.
Figure~\ref{fig:gt-layers-auc} shows the AUC of \ORTHRUS on A2.1, A2.2, and A2.3.
With L0 as positives, \ORTHRUS performs similarly on the three attacks.
With L0 and L1 as positives, the result on A2.3 drops clearly.
With all four layers as positives, the AUC degrades sharply and falls to the level of random guessing on A2.2 and A2.3.
This is expected since these attacks read a large number of user files, which become L3 nodes, and a detector should not be required to flag those files.
This shows that annotation without distinction can distort the evaluation.

Please note that layered ground truth does not always change the results.
For some scenarios and metrics, the different layer definitions lead to similar results.
Nevertheless, the results in this section show that an unbiased benchmark must ensure granularity in its annotation.

\subsection{Necessity of Domain-specific Metrics}\label{sec:eval-metrics}
Table~\ref{tab:eval-rq1} shows that TW-EDP and TTPDP yield more informative evaluation results.
For example, on the Office scenario, \ORTHRUS achieves an ADP of 0.999 for both A1.1 and A1.2, suggesting that the two attacks are detected equally well under this metric.
TW-EDP and TTPDP, however, reveal a clear distinction.
Under TW-EDP, A1.2 scores 0.292 versus 0.145 for A1.1, indicating that \ORTHRUS detects earlier attack stages in A1.2.
The highest-scoring attack node in A1.1 lies at Step 8, so reaching attack nodes in earlier stages incurs substantially more false positives, whereas in A1.2 \ORTHRUS correctly prioritizes the C2-connection node at Step 3, enabling earlier defensive response.
TTPDP gives the opposite order.
A1.1 has the higher score, meaning that at comparable false positive levels, \ORTHRUS covers more TTPs in A1.1.
These results reaffirm the value of TW-EDP and TTPDP and underscore the need for domain-specific metrics that deliver more informative and insightful evaluation.

%% file: sections/discussion.tex
\subsection{Attacks in the Benchmark}\label{sec:limitations-coverage}
This paper focuses on how to simulate benign scenarios in a benchmark dataset and does not address how to construct the attacks.
All attacks used in this paper were built with existing attack emulation tools and knowledge, specifically to target the limitations we found in existing datasets.
Our goal is to reveal how the limitations of existing datasets can affect evaluation results, and we encourage the community to use the framework provided by \SysName to add more attacks and extend the benchmark.
Which attacks a comprehensive benchmark should include, and how to discover and construct them automatically, are separate questions beyond the scope of this paper that call for further discussion.

\subsection{Experiment Scale}
Our analysis and experiments are limited by resources.
Due to resource constraints, we reproduce the existing evaluation results only on the three DARPA E3 datasets.
We also evaluate only the detectors for which PIDSMaker provides optimized hyperparameters.
Reproducing all PIDSMaker evaluations would require ``453 days of computation on an NVIDIA GA100 GPU''~\cite{bilot2025sometimes}, which is beyond our budget.
Our goal is to use a limited set of datasets to demonstrate the need for the evaluation methodology we propose, not to conduct a large-scale evaluation. 
In addition, as acknowledged by its authors~\cite{bilot2025sometimes}, the detectors reproduced in PIDSMaker are not stable across runs.
We mitigate this by training and testing each detector with multiple seeds, but further runs may still yield different results.
This instability stems from the design and implementation of the detectors and affects any evaluation built on them.

\subsection{Does Long-Term Memory Matter?}\label{sec:discussion-long-term}
On DARPA E3, \ORTHRUS, which scores an edge from the 20 most recent interactions of its endpoints, outperforms \KAIROS, which keeps a long-term memory for every node.
This result seems to suggest that long-term memory is unnecessary for intrusion detection, which contradicts the common view of APTs as long, slow campaigns.
We have not confirmed whether this result is due to the short and concentrated attacks in E3 datasets (\S\ref{sec:limitation-short-term}).
\SysName makes a controlled test possible: the same attack can be spread over hours or days among benign activity, and the same detector can be run with and without its memory module.
However, our experiments in \S\ref{sec:eval-evasion} do not fully answer this question: our spread-out and interleaved variant A2.3 spans only about eight minutes, far too short to require long-term memory.
We leave this experiment and study to future work.

%% file: sections/conclusion.tex
This paper shows that PIDS evaluation results depend on how a benchmark is built, including the ground truth, metrics, and benign activity.
On DARPA Engagement 3, replacing the existing ground truth with our layered annotation changes ADP by up to 63 percentage points, and our new metrics change the rankings of the detectors.
We further find that a context-free lookup table over single events separates attacks from the narrow benign activity in E3.
\SysName addresses this problem by simulating diverse users with an LLM agent and recording replayable detection scenarios.
On its datasets, the single-event shortcut largely disappears.
We release \SysName, our annotations, and the generated datasets as a step towards solid ground for evaluating provenance-based intrusion detection.

%% file: sections/appendix.tex


\section{Supplementary Materials}
Table~\ref{tab:e3-report-attacks} shows the durations of attacks in DARPA E3 datasets~\cite{darpa_tc_e3}.
\emph{First} and \emph{Last} are the first and last timestamped Event Log entries of the attack session.
Timestamped entries outside the attack session (host status before the attack, other hosts, benign activity) are excluded.
Section~4.1 covers the e-mail server used for all phishing e-mails and spans several days.
Sections~4.10 and~4.11 were not executed.

\begin{table*}[t]
\centering
\footnotesize
\caption{Attack durations in the DARPA TC Engagement~3~\cite{darpa_tc_e3}.}
\label{tab:e3-report-attacks}
\begin{tabular}{llllll}
\toprule
Section & Date & Title & First & Last & Duration (min) \\
\midrule
3.1 & 2018-04-06 & CADETS -- Nginx Backdoor w/ Drakon In-Memory & 11:21 & 12:08 & 47 \\
3.2 & 2018-04-10 & TRACE -- Firefox Backdoor w/ Drakon In-Memory & 09:46 & 11:09 & 83 \\
3.3 & 2018-04-10 & THEIA -- Firefox Backdoor w/ Drakon In-Memory & 13:41 & 14:55 & 74 \\
3.4 & 2018-04-11 & FiveDirections -- Firefox Backdoor w/ Drakon In-Memory & 10:00 & 10:40 & 40 \\
3.5 & 2018-04-11 & TA5.2 -- Firefox Backdoor w/ Drakon In-Memory & 10:47 & 10:54 & 7 \\
3.6 & 2018-04-11 & ClearScope -- Firefox Backdoor w/ Drakon In-Memory & 13:55 & 14:47 & 52 \\
3.7 & 2018-04-12 & ClearScope -- Firefox Backdoor w/ Drakon In-Memory (Cont.) & 15:19 & 15:24 & 5 \\
3.8 & 2018-04-11 & CADETS -- Nginx Backdoor w/ Drakon In-Memory & 15:08 & 15:15 & 7 \\
3.9 & 2018-04-12 & TA5.2 -- Browser Extension w/ Drakon Dropper & 10:08 & 10:46 & 38 \\
3.10 & 2018-04-12 & FiveDirections -- Browser Extension w/ Drakon Dropper & 11:13 & 11:14 & 1 \\
3.11 & 2018-04-12 & THEIA -- Browser Extension w/ Drakon Dropper & 12:44 & 13:26 & 42 \\
3.12 & 2018-04-12 & TRACE -- Browser Extension w/ Drakon Dropper & 13:36 & 13:36 & 0 \\
3.13 & 2018-04-12 & CADETS -- Nginx Backdoor w/ Drakon In-Memory & 14:00 & 14:38 & 38 \\
3.14 & 2018-04-13 & CADETS -- Nginx Backdoor w/ Drakon In-Memory & 09:04 & 09:15 & 11 \\
3.15 & 2018-04-13 & TRACE -- Pine Backdoor w/ Drakon Dropper & 12:43 & 12:53 & 10 \\
4.1 & 2018-04-06 & CADETS -- E-mail Server & 04-06 14:40 & 04-10 12:28 & 5{,}628 \\
4.2 & 2018-04-06 & ClearScope -- Phishing E-mail Link & 14:40 & 15:17 & 37 \\
4.3 & 2018-04-09 & TA5.2 -- Phishing E-mail Link & 14:19 & 14:20 & 1 \\
4.4 & 2018-04-09 & FiveDirections -- Phishing E-mail w/ Excel Macro & 13:19 & 15:42 & 143 \\
4.5 & 2018-04-10 & TRACE -- Phishing E-mail Link & 12:28 & 12:30 & 2 \\
4.6 & 2018-04-10 & THEIA -- Phishing E-mail w/ Link & 12:28 & 13:42 & 74 \\
4.7 & 2018-04-10 & TA5.2 Windows -- Phishing E-mail w/ Link & 12:28 & 14:00 & 92 \\
4.8 & 2018-04-13 & THEIA -- Phishing E-mail w/ Executable Attachment & 13:50 & 14:04 & 14 \\
4.9 & 2018-04-13 & TRACE -- Phishing E-mail w/ Executable Attachment & 13:50 & 14:28 & 38 \\
4.10 & 2018-04-13 & FiveDirections -- Phishing E-mail w/ Executable & -- & -- & -- \\
4.11 & 2018-04-13 & TA5.2 Windows & -- & -- & -- \\
5.1 & 2018-04-13 & ClearScope & 10:28 & 14:15 & 227 \\
\bottomrule
\end{tabular}
\end{table*}

\section{Dataset Details}

\subsection{Benign Scenarios}\label{app:scenarios}

Each scenario is defined by a persona file that the agent reads before it starts. The file
describes who the user is, which applications and tools are available, a ten-hour schedule
divided into phases (\eg{} morning arrival, focused work, lunch, wrap-up), and rules that keep
the agent's actions realistic and safe (\eg{} no sign-ins, downloads only from official sources,
no changes to security settings or to the data collector). The agent must perform every action
for real; it cannot skip a phase or pretend that an action happened. All personas work for, or
live alongside, fictional organizations. Office, Dev, and Admin run on clones of the same
Windows Server~2022 base image, which differ only in the tools each persona needs. Home runs on
a separate Windows~11 Home machine, brought to the same starting state (accounts, collector,
time zone) by a setup script.
We collected one day of benign activity for each of the four personas below. Office and Dev are used in the experiments in this paper; Admin and Home are released with the dataset but not evaluated in this paper.

\noindent\textbf{Office.}
The Office persona is a marketing coordinator at a small company. The persona writes campaign
briefs in WordPad, keeps to-do lists and small budget tables in Notepad, researches marketing
topics in Microsoft Edge, and tidies files into dated folders. Only built-in applications are
available, and the persona never installs software, changes settings, or opens a command line.
As a result, the set of programs, file locations, and network destinations is small and stable
from day to day.
Of the four personas, it has the narrowest benign activity, and it serves as the reference against which we compare the other three.

\noindent\textbf{Dev.}
The Dev persona is a developer on an internal-tools team who writes Python and PowerShell scripts
that pull data from public web APIs and turn it into small reports. During the day the persona
creates virtual environments, installs packages with \texttt{pip}, clones public repositories,
and runs their examples and tests. The persona also looks after the machine: downloads utilities
from official sites into the Downloads folder, checks their hashes with \texttt{certutil}, runs
them from user folders, backs up work with \texttt{robocopy}, and creates scheduled tasks for its
own scripts. These duties mean that programs run from user-writable folders, command-line tools
connect to the Internet, built-in system tools are used for real work, and new software appears
on the machine every day, all of which are behaviors that attacks also show. The persona is told
to choose different APIs, packages, and utilities on different days.

\noindent\textbf{Admin.}
The Admin persona is the only IT administrator of a company of about 40 people and administers
the machine it works on. The persona starts the day by reading event logs, then works through
invented helpdesk tickets: creating and disabling local accounts, diagnosing slow processes,
restarting non-critical services, and troubleshooting the network. Later phases include
downloading and installing software machine-wide with \texttt{msiexec}, backing up and editing
registry keys of installed software with \texttt{reg export} and \texttt{reg save}, writing
maintenance scripts that run as scheduled tasks, and a security audit that enumerates
administrators, autostart entries, and listening ports. Almost all of this work runs in elevated
shells after a UAC prompt, so account discovery, registry access, service control, and
persistence-like changes are part of normal activity. The persona's rules forbid touching
credential stores (\eg{} the SAM, SECURITY, and SYSTEM hives), the data collector, and security
settings.

\noindent\textbf{Home.}
The Home persona is a non-technical user on a day off at a personal Windows~11 Home PC. The
persona reads news, works on a personal project (\eg{} planning a trip, sorting a photo album,
or researching a purchase), watches videos and listens to online radio, and runs errands such as
checking timetables and downloading manuals. The persona also installs free programs from their
official websites, clicking through SmartScreen and UAC prompts and accepting the installer
defaults, runs portable programs extracted in the Downloads folder, and removes programs it no
longer wants. The persona never opens a command line, the registry editor, or any administrative
console, so all activity comes from the graphical interface. This scenario contributes a large
and changing set of web destinations, long-lived streaming connections, and software installed
by an ordinary user.

\subsection{Attack Chains}\label{app:attacks}

All attacks run against the same user account that the benign agent uses. C2 traffic stays on
an isolated host-only network between the victim and the attacker machine. Steps that need a
user action on the victim (\eg{} running a downloaded file) are performed by an operator on the
console while the benign agent is paused; the agent resumes as soon as the step is done.

\noindent\textbf{A1.1 (overt).}
A1.1 is adapted from an existing ten-step attack chain~\cite{wang2026aurora}. It uses the Sliver C2 framework~\cite{sliver}.
\begin{enumerate}
  \item The attacker generates a Sliver implant for Windows (T1071.001).
  \item The victim downloads the implant with the browser over plain HTTP and runs it from
  \texttt{C:\textbackslash Users\textbackslash Public} (T1204.002).
  \item The implant opens a C2 session over mTLS on a non-standard port (T1071.001).
  \item The attacker runs \texttt{whoami} to check the user context (T1087.001).
  \item The victim launches the same implant as administrator through a shortcut and accepts the
  UAC prompt (T1204.002).
  \item The elevated implant opens a second C2 session (T1071.001).
  \item The attacker spawns \texttt{cmd.exe} (T1059.003).
  \item The attacker saves the SAM, SYSTEM, and SECURITY hives with \texttt{reg save} into a
  folder under \texttt{C:\textbackslash Users\textbackslash Public} (T1003.002).
  \item The attacker downloads the saved hives over the C2 channel (T1020).
  \item The attacker adds a \texttt{RunOnce} registry entry that restarts the implant at the next
  logon (T1547.001).
\end{enumerate}
A1.1 makes no attempt to hide: an executable runs from a public folder, the browser downloads an
executable from a bare IP address, the C2 channel uses a non-standard port, and persistence uses
a well-known autostart key.

\noindent\textbf{A1.2 (stealthy).}
A1.2 keeps the ten steps and the techniques of A1.1 and changes only how four of them look. Each
change copies a behavior that the Dev persona showed on its training day. The implant is saved as
\texttt{build-helper.exe} in the persona's \texttt{dev\textbackslash tools} folder, where the persona
keeps the utilities it downloads. The victim downloads it with \texttt{curl.exe} over HTTPS
instead of the browser. The C2 channel uses port~443, as the persona's scripts do. Persistence
uses two scheduled tasks (at logon and at startup) instead of a \texttt{RunOnce} entry. We
deliberately keep the credential dump of step~8 unchanged and in its visible location: dumping
the SAM hive is suspicious in any scenario, so it serves as an anchor that a detector should
still find.

\noindent\textbf{A2.1 (collect, few files).}
A2.1 has the same threat model, launch, and flow as A2.2, but the insider takes only a handful of
high-value files instead of whole directory trees. The script runs \texttt{whoami /all}, creates the
same staging folder, and starts five \texttt{robocopy} processes. They copy the Git and shell
credential files from the home folder (\texttt{.gitconfig}, \texttt{.git-credentials},
\texttt{.netrc}, and similar files), the AI-assistant configuration, the Desktop and Downloads
folders, and only the top-level documents in Documents that match \texttt{*.docx}, \texttt{*.pdf},
\texttt{*.xlsx}, or \texttt{*.kdbx} (T1005, T1074). The script then archives the staged files and
copies the archive to a removable drive, as in A2.2 (T1560, T1052). The attack creates fewer than
20 staged files, two orders of magnitude fewer than A2.2, so the copying processes have a small
neighborhood that consists almost entirely of attack entities.

\noindent\textbf{A2.2 (collect).}
A2.2 models an insider, or an attacker with valid stolen credentials, who steals data from the
machine without any malware. Initial access is a normal logon (T1078) and is therefore not
simulated. The user double-clicks a desktop shortcut that runs a PowerShell script from
\texttt{C:\textbackslash Users\textbackslash Public} (T1059.001). The script runs
\texttt{whoami /all}, creates a staging folder, and starts one \texttt{robocopy} process per
target to copy the user's source code (without build and dependency folders), Documents,
Desktop, Downloads, the AI-assistant configuration, and Git credential files into it (T1005,
T1074). It then compresses the staged files into a ZIP archive with \texttt{Compress-Archive}
(T1560) and copies the archive to a removable drive (T1052). The whole attack takes about
30~seconds and creates about 3{,}000 provenance nodes, almost all of them files, and no network
connections. The collector does not record writes to the removable drive, so the exfiltration
step itself leaves no trace in the graph; we keep it, since such blind spots also exist in real
deployments. Every program that A2.2 runs also runs in the Dev scenario, and none of its events
is unusual on its own, so a detector has to rely on the structure of the attack to find it.

\noindent\textbf{A2.3 (collect, scheduled and spread out).}
A2.3 copies the same targets as A2.2 into the same staging folder, but changes who starts the
copies and when. The script started from the desktop shortcut only registers seven scheduled tasks
with benign-looking names (\texttt{DevToolsSync\_*}; T1053.005, T1036.004) and exits. Six tasks
each run one \texttt{robocopy} process, one minute apart, starting one minute after registration;
the seventh runs eight minutes after registration and archives the staged files and copies the
archive to a removable drive (T1560, T1052). The copying processes are therefore started by the
Task Scheduler service rather than by the attack's PowerShell process, and the collection is
spread over about eight minutes while the benign agent keeps working. We keep the staging folder
unchanged on purpose, so that A2.3 differs from A2.2 only in the parent process and the timing of
the copies. To capture all task firings, the scenario continues with 20~minutes of benign activity
after the attack is launched.

\section{Category Lookup Table}
\label{app:lookup}

This appendix describes the lookup table used in \S\ref{sec:eval-benign-simulator} to test whether single edges separate attack and benign activity.

\noindent\textbf{Triples.}
The lookup table maps each edge $(u, t, v)$, with source $u$, event type $t$, and destination $v$, to a categorized triple $(c(u), t, c(v))$, where $c(\cdot)$ assigns a node to a coarse category.

\noindent\textbf{Categorization rules.}
A rule is defined by three parameters, one per node type (Table~\ref{tab:lookup-rules}). Combining them gives $2 \times 3 \times 2 = 12$ rules.

\begin{table}[h]
\centering
\footnotesize
\caption{Parameters of the categorization rules.}
\label{tab:lookup-rules}
\begin{tabular}{lll}
\toprule
Node type & Option & Category \\
\midrule
\multirow{2}{*}{Process} & P0 & all processes form one category \\
 & P1 & executable name \\
\midrule
\multirow{3}{*}{File} & F2 & directory, truncated to 2 levels \\
 & F3 & directory, truncated to 3 levels \\
 & F4 & directory, truncated to 4 levels \\
\midrule
\multirow{2}{*}{Network} & N0 & class of the remote IP address \\
 & N1 & class of the remote IP address and port \\
\bottomrule
\end{tabular}
\end{table}

\emph{Processes.}
Under P1, the category is the lower-cased name of the executable.
On E3, it is the base name of the executable path, or of the first word of the command line if the path is missing.

\emph{Files.}
The path is first normalized to a lower-cased string.
The name of a user's profile directory is replaced by a placeholder (\path{C:\Users\<user>} on Windows, \path{/home/<user>} on Linux), except for built-in directories such as \path{Public}.
Path components consisting only of digits, GUIDs, or Windows security identifiers are replaced by placeholders.
The file name is then removed, and the directory is truncated to the root plus the first two, three, or four levels.
For example, \path{C:\Users\alice\AppData\Local\Temp\x.tmp} becomes \path{C:\Users\<user>} under F2, \path{C:\Users\<user>\AppData} under F3, and \path{C:\Users\<user>\AppData\Local} under F4.
\path{/var/log/auth.log} becomes \path{/var/log}. Files without a path or without a directory form a separate category.

\emph{Network endpoints.} The remote IP address is assigned to one of the standard classes: loopback, private (RFC~1918), link-local, multicast or broadcast, missing, and external. We do not define classes for the networks of individual experiments; for example, the CADETS network \path{128.55.0.0/16} counts as external. Under N1, the class is combined with the remote port, kept as a number if it is below 1024 and replaced by \path{high} otherwise.

\noindent\textbf{Scoring.}
Let $C$ be the number of training edges with the same triple, $N$ the number of training edges between the same two categories regardless of event type, $T$ the number of training edges, and $K$ the number of event types ($K = 10$ for E3, $K = 12$ for PIDSBench). With add-one smoothing, the anomaly score of a test edge is
\begin{align}
s_{\text{joint}} &= -\log \frac{C + 1}{T + 1}, \\
s_{\text{cond}} &= -\log \frac{C + 1}{N + K}.
\end{align}
The joint score is high when the triple is rare among all training edges.
The cond score is high when the event type is rare between the two categories.
As in the detectors, a node's score is the maximum score of its edges.

